\documentclass[review,3p]{elsarticle}

\usepackage[english]{babel}
\usepackage{amsmath}
\usepackage{amssymb}
\usepackage{dsfont}
\usepackage{graphicx}
\usepackage[colorlinks=true, allcolors=blue]{hyperref}
\usepackage{xurl}
\usepackage{enumitem}
\usepackage{makecell}
\usepackage{bbold}
\usepackage{commath}
\usepackage{float}
\usepackage{longtable}

\usepackage{standalone}
\usepackage{tikz} 
\usepackage{xfp}
\usetikzlibrary{shapes,arrows}

\usepackage[labelsep=period]{caption}
\usepackage{multirow}
\usepackage{multicol}

\usepackage{lineno}

\usepackage{bm}
\usepackage{mathtools}
\usepackage{comment}
\usepackage{pbox}
\usepackage{xcolor}
\usepackage[table]{xcolor}
\usepackage{subcaption}
\usepackage{tabularx}
\usepackage{booktabs}

\usepackage[ruled,linesnumbered,vlined]{algorithm2e}
\SetKwInput{KwIn}{Input}
\SetKwInput{KwOut}{Output}

\graphicspath{ {image/} }

\usepackage{nameref}

\usepackage{titlesec}
\titleformat{\paragraph}[runin]{\normalfont\normalsize\bfseries}{\theparagraph}{1em}{}
\titlespacing*{\paragraph}{0pt}{0pt}{1em}{}

\usepackage{lipsum}
\makeatletter \def\ps@pprintTitle{\let\@oddhead\@empty \let\@evenhead\@empty \def\@oddfoot{\hfill\today} \let\@evenfoot\@oddfoot} \makeatother

\begin{document}

%\linenumbers

\begin{frontmatter}

\title{Risk Forecasting of Aortic Growth Using Conditional Normalising Flows: \\A UK Biobank Study}

\author[1]{Ji-Eun Byun\corref{cor1}}
\ead{j.byun@imperial.ac.uk}
\address[1]{Department of Civil and Environmental Engineering, Imperial College London, United Kingdom}

\author[2,5]{Andrew McBride}
\ead{andrew.mcbride@glasgow.ac.uk}

% \author[3]{Robbie Brodie}
% \ead{r.brodie@terumo.com}
% \address[3]{Terumo Aortic, Paisley, United Kingdom}

\author[4]{Mark Danton}
\ead{mark.danton@glasgow.ac.uk}
\address[4]{School of Cardiovascular and Metabolic Health, University of Glasgow, United Kingdom}

\author[2,5]{Ankush Aggarwal}
\ead{ankush.aggarwal@glasgow.ac.uk}
\address[2]{James Watt School of Engineering, University of Glasgow, United Kingdom}

\address[5]{Glasgow Computational Engineering Centre, University of Glasgow, Glasgow, United Kingdom}

\cortext[cor1]{Corresponding author}

\begin{abstract}
%\begin{linenumbers}
Aortic growth is an important clinical criteria for the diagnosis and management of aortic diseases. However, its risk assessment currently relies on linear nomograms that assume Gaussian residuals with constant variance, limiting their ability to capture nonlinear covariate dependencies or provide flexible, threshold-free probabilistic forecasts. This study explores a personalised probabilistic framework for forecasting descending aortic diameter growth two years ahead from cardiovascular magnetic resonance imaging data in the UK Biobank. Five conditional normalising flow architectures---rational-quadratic neural spline flow, masked autoregressive flow, neural autoregressive flow, block neural autoregressive flow, and continuous normalising flow---are systematically compared against a linear regression baseline using conditional log-likelihood, continuous ranked probability score, and probability integral transform calibration, with Bayesian hyperparameter optimisation. Among the models evaluated, the continuous normalising flow achieves the most consistent performance across both male and female cohorts. From the learned conditional densities, exceedance probabilities are derived for a growth threshold, i.e., the probability that two-year diameter growth exceeds a given value. Population-level analysis of the predicted risks indicates that individuals with large aorta area and low distensibility constitute the highest-risk cohort. However, at the individual level the models do not fully separate the exceeded and non-exceeded cohorts. This suggests that the available covariates---age, body surface area, aortic distensibility, and aortic area---are insufficient to fully discriminate rapid-growth samples, motivating future work on enriched feature sets and hybrid data-driven and biomechanical approaches for which normalising flows provide a more capable foundation than conventional nomograms.
%\end{linenumbers}
\end{abstract}


\end{frontmatter}

\section{Introduction}

American Heart Association (AHA) and American College of Cardiology (ACC) recommended guidelines for aortic disease diagnosis include the criterion of aortic growth rate (i.e., dilation), with abnormally high growth cases recommended for intervention \citep{AHA2022guidelines}. However, the factors that increase the risk for high growth remain unknown. The current clinical standard for assessing aortic dilation relies on linear regression nomograms that predict normal aortic diameter from age, sex, and body surface area (BSA), then flag individuals exceeding a z-score threshold (typically $\ge$ 2). \citet{wolak2008aortic} defined normal limits of descending and ascending thoracic aortic dimensions by age, sex, and BSA using non-contrast cardiac CT in a large low-risk population, producing linear diameter-prediction formulae that incorporate an age–sex interaction term. Similarly, \citet{devereux2012normal} developed predictive nomograms for reference aortic root diameter using echocardiography as a function of age, BSA, and sex. These nomograms are widely adopted in clinical guidelines \citep{Mazzolai2024ESCGuidelines}.

Despite their transparency and minimal data requirements, these linear nomograms embed strong distributional assumptions: residuals around the predicted diameter are assumed Gaussian with constant variance. If the conditional distribution of aortic dimensions is skewed or heteroscedastic, then z-score thresholds derived from these assumptions may systematically misclassify individuals at the tails. Furthermore, the complex dependence among demographic and biological variables — including sex, age, and race — suggests potential nonlinearity in how these variables jointly influence aortic dimensions \citep{Patel2022WASEAorticRoot, Cantinotti2016AortaNomograms}, which linear models cannot capture. 

Motivated by these limitations, a growing body of work, particularly in the broader bioengineering context, employs more flexible probabilistic models that relax these assumptions. For example, the GAMLSS (Generalized Additive Models for Location Scale and Shape) framework has been employed to overcome the bias observed in z-score and linear models \citep{Heller2022DistributionalRegression, Bethlehem2022BrainCharts}. Machine learning regression methods, such as random forests and support vector machines, have also been adopted to capture nonlinear dependence between geometric and biomechanical features \citep{LindquistLiljeqvist2021AAA, Abbas2025AorticAI}. Other approaches include the geometric Brownian motion model \citep{Ristl2022AAAGrowth}, copulas \citep{kumar2007copula, briseno2025boosting}, and hierarchical Bayesian models \citep{aggarwal2025heterogeneity}. Yet, implementation of these methods requires a rigorous assessment of their fit to the data at hand, as their parametric structure may prevent them from making a high-fidelity representation of the underlying distribution.

Normalising flows offer a more flexible alternative by parameterising invertible transformations through artificial neural networks, enabling expressive density estimation without strong distributional assumptions \citep{papamakarios2021normalizing}. In biomedical settings, normalising flows have been applied to electronic health records for density estimation and synthetic data generation \citep{Su2023DPNormalizingFlows}, clinical trial data synthesis \citep{Liu2025SyntheticDataReview}, and disease prediction under class imbalance \citep{Kim2024ConditionalNF}. However, their application remains unexplored in aortic dimension reference modelling.

The flexibility of normalising flows comes at the cost of requiring large sample sizes, which are often limited in cardiovascular reference modelling. The UK Biobank cardiovascular magnetic resonance (CMR) imaging study offers new potential in this regard, providing large-scale standardised imaging data \citep{Petersen2016UKBiobankCMR}. Within this resource, cardiac and aortic phenotypes have been characterised across nearly 27,000 participants \citep{Bai2020PheWASCardiacAortic}, and genetic associations with aortic distensibility have been identified \citep{Pirruccello2022AortaDLGenetics}. Importantly, the repeat imaging of approximately 5,000 participants presents a unique, timely opportunity for longitudinal modelling of aortic growth.

This study proposes a personalised probabilistic framework for forecasting aortic growth from electronic health records at the next follow-up scan, on average 2.68 years later. In other words, the overarching aim is to be able to forecast the risk of abnormally high aortic growth, so that patient follow-up can be appropriately scheduled. To capture the high nonlinearity inherent in the data, we employ conditional normalising flows, evaluating five architectures (RQ-NSF, MAF, NAF, Block-NAF, CNF) against a standard linear regression baseline. From the learned conditional densities, exceedance probabilities for clinically relevant thresholds can be derived, offering a pathway towards highly flexible risk assessment as large-scale biomedical data collection programmes mature.

\section{Method}

\subsection{Data}

This study used demographic and cardiovascular magnetic resonance (CMR) imaging data from the UK Biobank, acquired under the standard imaging protocol described by \citet{Petersen2016UKBiobankCMR}. The analysis was restricted to participants with valid descending aortic measurements at two imaging visits (initial and the repeat visit). The CMR images from repeat visits were segmented following the automated approach by \citet{Bai2020PheWASCardiacAortic}. The final cohort comprised 3,687 subjects, including 1,829 males and 1,858 females. The outcome variable was the annual descending aortic diameter growth rate between the two visits, computed as
\[
2\frac{\sqrt{a_2 / \pi} - \sqrt{a_1 / \pi}}{g_2 - g_1},
\]
where \(a_1\) and \(a_2\) denote the descending aortic areas (minimum over the cardiac cycle, at diastole) measured at the first and repeat imaging visits, respectively, and \(g_1\) and \(g_2\) are the corresponding ages at the two imaging visits. The two imaging visits were on an average $2.68\pm1.2$ years apart (with a minimum of 1 year and a maximum of 8 years apart). Predictor variables at the baseline (i.e., at the initial visit) were selected with reference to established studies \citep{wolak2008aortic,devereux2012normal,Redheuil2013AorticDistensibility}, and included age, body surface area (BSA), descending aortic distensibility, and aortic area. 

\begin{figure}[h!]
    \centering
    \centering
    \includegraphics[scale = 0.67]{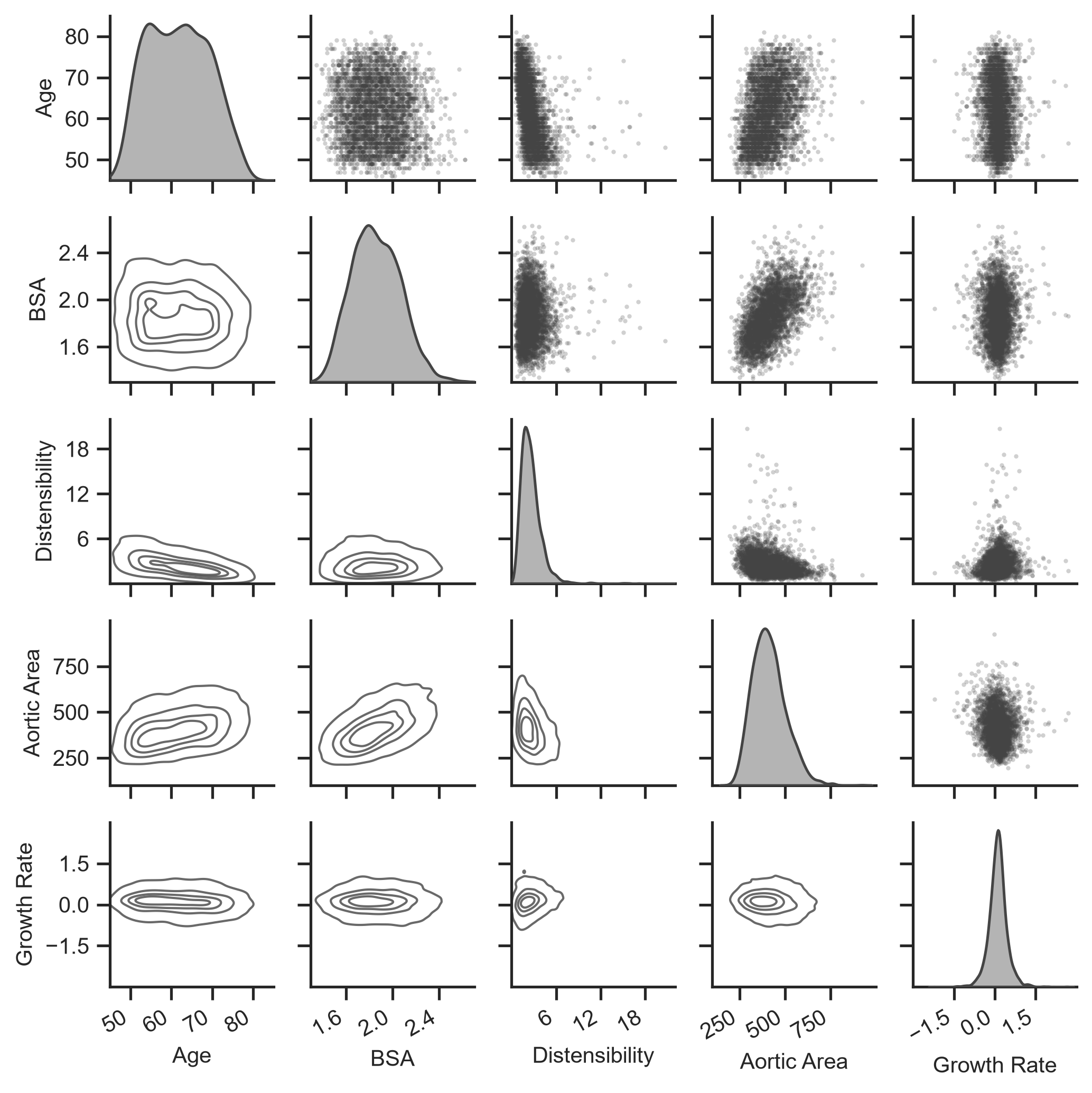}
    \caption{Pairplots of the analysed cohort. The variables denote age, BSA, descending aortic distensibility, aortic area, and annual aortic diameter growth in order.}
    \label{fig:pairplot}
\end{figure}

Summary statistics of the analysed cohort are reported in Table~\ref{tab:demographics}. Participants' ages ranged from 46 to 81 years. On average, participants had a BSA of 1.86~m$^2$ and a descending aortic area of 412.4~mm$^2$ (equivalent to a diameter of 22.92~mm). The mean annual descending aortic diameter growth was 0.107~mm/year. The pairplots in Fig.~\ref{fig:pairplot} further illustrate the distributions of the selected variables and their pairwise relationships across the cohort. Age is negatively correlated with distensibility, while positively correlated with aortic area. Aortic area shows positive correlations with BSA and negative correlations with distensibility. On the other hand, the aortic diameter growth rate does not show clear patterns in relation to other variables, underlining the high nonlinearity of the prediction task.

\begin{table}[htbp]
\centering
\caption{Summary statistics of the analysed cohort. Values are reported as mean (standard deviation) [range].}
\label{tab:demographics}
\begin{tabular}{lc}
\toprule
 & All participants (N = 3687) \\
\midrule
Age (years) 
& 61.7 (7.5) [46.0, 81.0] \\

Body surface area (m$^2$) 
& 1.86 (0.21) [1.33, 2.63] \\

\makecell[l]{Descending aortic distensibility\\[-5pt]($10^{-3}$ mmHg$^{-1}$)}
& 2.62 (1.55) [0.256, 23.005] \\

\makecell[l]{Aorta area\\[-5pt](mm$^2$)}
& 412.4 (91.1) [195.5, 925.1] \\

\makecell[l]{Annual descending aortic diameter growth\\[-5pt](mm/year)}
& 0.107 (0.341) [-2.22, 2.70] \\

\bottomrule
\end{tabular}
\end{table}

\subsection{Selected probability models for annual aortic diameter growth}

\subsubsection{Conditional normalising flows}

\paragraph{Overview.} Let \(\mathbf{X} \in \mathbb{R}^d\) denote the vector of covariates and \(Y \in \mathbb{R}\) the annual aortic diameter growth. Conditional normalising flows model the conditional density \(p_{Y\mid \mathbf{X}}(Y \mid \mathbf{X}=\mathbf{x})\) by transforming a simple base random variable \(Z \sim p_Z(z)\), typically standard normal, through an invertible mapping \(f_\theta(\cdot; \mathbf{x})\):
\begin{equation}
Y = f_\theta(Z; \mathbf{x}), \qquad Z \sim \mathcal{N}(0,1).
\end{equation}
Let \(g_\theta(\cdot; \mathbf{x}) = f_\theta^{-1}(\cdot; \mathbf{x})\) denote the inverse transformation. The conditional density is then given by the change-of-variables formula:
\begin{equation}
p_{Y\mid \mathbf{X}}(y \mid \mathbf{x})
=
p_Z\!\left(g_\theta(y; \mathbf{x})\right)
\left|
\frac{\partial g_\theta(y; \mathbf{x})}{\partial y}
\right|.
\end{equation}
The model parameters \(\theta\) are estimated by maximising the conditional log-likelihood over the training data. This framework enables flexible, distribution-free modelling of \(p_{Y\mid \mathbf{X}}(Y \mid \mathbf{X})\), allowing the shape of the predictive distribution to vary with sample-specific covariates \citep{papamakarios2021normalizing, Wen2022WindPowerCNF}.

\paragraph{Rational--quadratic neural spline flow.}
Rational--quadratic neural spline flow (RQ-NSF) parameterises the transformation \(f_\theta\) using monotone rational--quadratic splines \citep{Durkan2019NeuralSplineFlows}. For a one-dimensional target, the transformation is a monotonic piecewise-defined function whose parameters are predicted by a neural network conditioned on \(\mathbf{x}\). Compared with affine transformations, spline-based flows can represent complex nonlinear distortions, enabling flexible modelling of skewness and tail behaviour in the conditional distribution of aortic growth.

\paragraph{Masked autoregressive flow.}
Masked autoregressive flow (MAF) constructs the transformation as a composition of autoregressive bijections \citep{Papamakarios2017MAF}. In the conditional setting, the transformation parameters depend on the covariates \(\mathbf{x}\). While the autoregressive structure is trivial for a scalar target, stacking multiple transformations yields a highly flexible family of monotone mappings.

\paragraph{Neural autoregressive flow.}
Neural autoregressive flow (NAF) extends autoregressive flows by replacing affine transformations with strictly monotonic neural networks \citep{Huang2018NAF}. This allows more complex nonlinear relationships between \(Y\) and \(\mathbf{X}\) to be captured.

\paragraph{Block neural autoregressive flow.}
Block neural autoregressive flow (block-NAF) is a variant of neural autoregressive flow that employs unconstrained monotonic neural networks to parameterise the transformation while preserving invertibility. By relaxing structural constraints in the transformation network, block-NAF provides additional flexibility in representing complex densities.

\paragraph{Continuous normalising flow.}
Continuous normalising flow (CNF) defines the transformation through a continuous-time dynamical system \citep{Grathwohl2018FFJORD}. Specifically, the latent variable evolves according to an ordinary differential equation:
\begin{equation}
\frac{d \mathbf{z}(t)}{dt} = f_\theta(\mathbf{z}(t), t, \mathbf{x}),
\end{equation}
where the vector field is parameterised by a neural network and conditioned on \(\mathbf{x}\). The density is updated using the instantaneous change-of-variables formula. CNF provides a highly flexible transformation family and avoids the need to specify a fixed number of discrete transformation steps.

\subsubsection{Baseline models}

\paragraph{Linear regression}
Conditional linear regression assumes a Gaussian conditional distribution with constant variance:
\begin{equation}
Y \mid \mathbf{X}=\mathbf{x} \sim \mathcal{N}(\beta_0 + \beta^\top \mathbf{x}, \sigma^2),
\end{equation}
where \(\beta_0\), \(\beta\), and \(\sigma^2\) are estimated from the training data. This model provides a simple parametric benchmark, allowing the benefits of flexible conditional density models to be assessed. It also underlies the linear nomograms that are widely used in clinical practice \citep{wolak2008aortic,devereux2012normal}, so it represents current standard approaches. 

\paragraph{Gaussian mixture model}
A conditional Gaussian mixture model (GMM) assumes that the conditional distribution of $Y$ can be represented as a weighted sum of Gaussian components:
\begin{equation}
p_{Y\mid \mathbf{X}}(y \mid \mathbf{x})
=
\sum_{k=1}^{K}
\pi_k(\mathbf{x})
\,
\mathcal{N}\!\left(y \mid \mu_k(\mathbf{x}), \sigma_k^2(\mathbf{x})\right),
\end{equation}
where \(K\) is the number of mixture components, \(\pi_k(\mathbf{x})\) are non-negative mixture weights satisfying \(\sum_{k=1}^{K}\pi_k(\mathbf{x})=1\), and \(\mu_k(\mathbf{x})\) and \(\sigma_k^2(\mathbf{x})\) denote the component-specific conditional mean and variance, respectively. The component parameters and mixture weights are estimated from the training data, typically using maximum likelihood. Compared with linear regression, the Gaussian mixture model can represent multimodal conditional distributions, while remaining within a relatively interpretable parametric framework. 

\subsection{Model training, validation, and evaluation}

The resulting dataset $\{(\mathbf{x}_i, y_i)\}_{i=1}^N$, was evaluated using 5-fold cross-validation. For each fold, 68\%, 12\%, and 20\% of the dataset were divided into training, validation, and test subsets, respectively. The validation subset was used for hyperparameter tuning and early stopping, while the testing subset was used for performance evaluation. All conditioning variables and the target variable were standardised using z-score normalisation based on the training-set statistics, and the same scaling parameters were then applied to the validation and test sets. 

For each conditional normalising flow model, the parameters $\theta$ were learned by maximising the average conditional log-likelihood over the training data,
\begin{equation}
\mathcal{L}(\theta)
=
\frac{1}{N_{\text{train}}}
\sum_{i \in \mathcal{D}_{\text{train}}}
\log p_{{Y\mid \mathbf{X}};\theta}(y_i \mid \mathbf{x}_i).
\end{equation}
Training was performed using the Adam optimiser with  mini-batches of size 256, and early stopping was applied based on the validation conditional log-likelihood with a patience of 15 epochs; the model parameters corresponding to the best validation score were restored at the end of training. Hyperparameters of the flow models, including the hidden width, number of transformations, and number of hidden layers, were selected using Optuna, an automated Bayesian hyperparameter optimisation framework \citep{akiba2019optuna}. For the linear regression model baseline, the parameters were fitted directly without such tuning.

The trained models were then evaluated on the held-out test subset using conditional log-likelihood (CLL), continuous ranked probability score (CRPS) \citep{matheson1976scoring, gneiting2007strictly}, and probability integral transform (PIT) \citep{dawid1984present, gneiting2007probabilistic}. These metrics assess complementary aspects of probabilistic forecast quality.
CLL is a local score, depending only on the predictive density evaluated at the observed value. It rewards placing density on the observed value and penalises predictions that assign low density to it, which makes it sensitive to outliers. 
CRPS is a global score, integrating the squared difference between the predictive and empirical cumulative distribution functions across all thresholds. As a result, it grows with the distance between the prediction and the observation and rewards forecasts that are both calibrated and sharp. 
PIT complements both by assessing calibration alone, testing whether observations fall uniformly across the predicted quantiles. 

The average CLL was computed as
\begin{equation}
\mathrm{CLL}
=
\frac{1}{N_{\text{test}}}
\sum_{i \in \mathcal{D}_{\text{test}}}
\log p_{Y\mid \textbf{X}; \theta}(y_i \mid \mathbf{x}_i),
\end{equation}
where a larger value indicates a better fit of the predictive conditional density to the observed outcomes. To evaluate the overall quality of the predictive distribution in terms of both sharpness and calibration, the CRPS was computed for each test observation as
\begin{equation}
\mathrm{CRPS}(F_i, y_i)
=
\mathbb{E}_{Y \sim F_i}\left[|Y-y_i|\right]
-
\frac{1}{2}\mathbb{E}_{Y,Y' \sim F_i}\left[|Y-Y'|\right],
\end{equation}
where $F_i(\cdot)$ denotes the predictive conditional distribution for the $i$th observation. In the implementation, these expectations were approximated using 1,000 Monte Carlo samples drawn from the fitted predictive distribution, and lower CRPS values indicate better probabilistic predictions. Calibration was further assessed using the PIT value,
\begin{equation}
\mathrm{PIT}_i
=
F_i(y_i)
=
\int_{-\infty}^{y_i} p_{Y\mid \textbf{X}; \theta}(y \mid \mathbf{x}_i)\,dy,
\end{equation}
which should be uniformly distributed on $[0,1]$ for a well-calibrated model. For the flow models, PIT values were approximated using the empirical cumulative distribution obtained from sampled predictions, while for linear regression baselines they were computed from the corresponding closed-form cumulative distribution functions. All metrics were computed separately for each fold, and the final results were summarised as the mean and standard deviation across folds to quantify overall generalisation performance and its variability under different train-test partitions.

\section{Results}

\subsection{Model training performance}\label{subsec:training}

\begin{figure}[h!]
    \centering
    \begin{subfigure}[b]{0.49\textwidth}
        \centering
        \includegraphics[width=\linewidth]{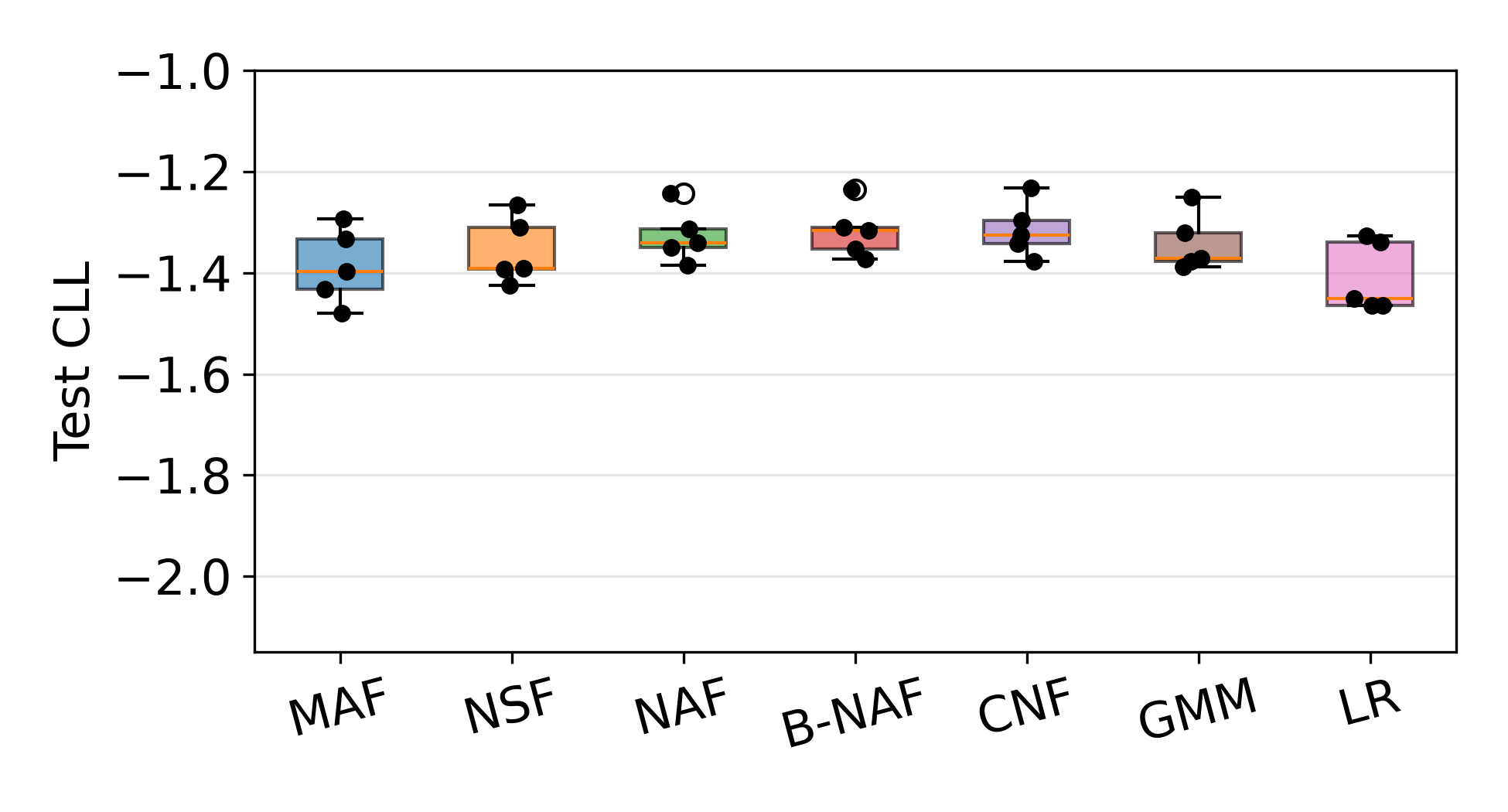}
        \caption{}
        \label{subfig:cll}
    \end{subfigure}
    \hfill
    \begin{subfigure}[b]{0.49\textwidth}
        \centering
        \includegraphics[width=\linewidth]{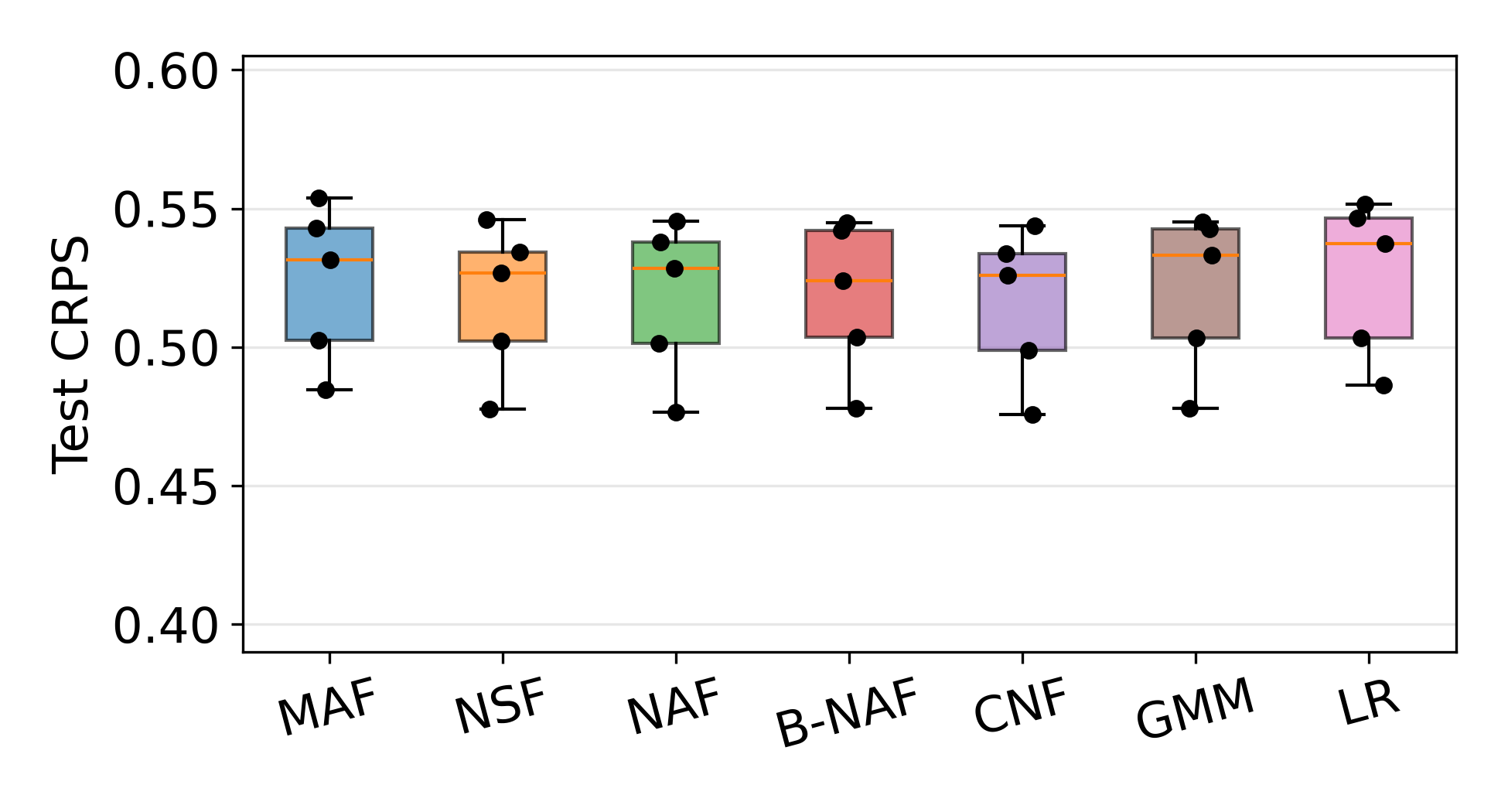}
        \caption{}
        \label{subfig:crps}
    \end{subfigure}
    
    \caption{Predictive performance on five test datasets. (a) CLL, where higher values indicate better predictive performance. (b) CRPS, where lower values indicate better predictive performance.}
    \label{fig:cll_crps}
\end{figure}

\begin{figure}[h!]
    \centering
    \begin{subfigure}[b]{0.24\textwidth}
        \centering
        \includegraphics[width=\linewidth]{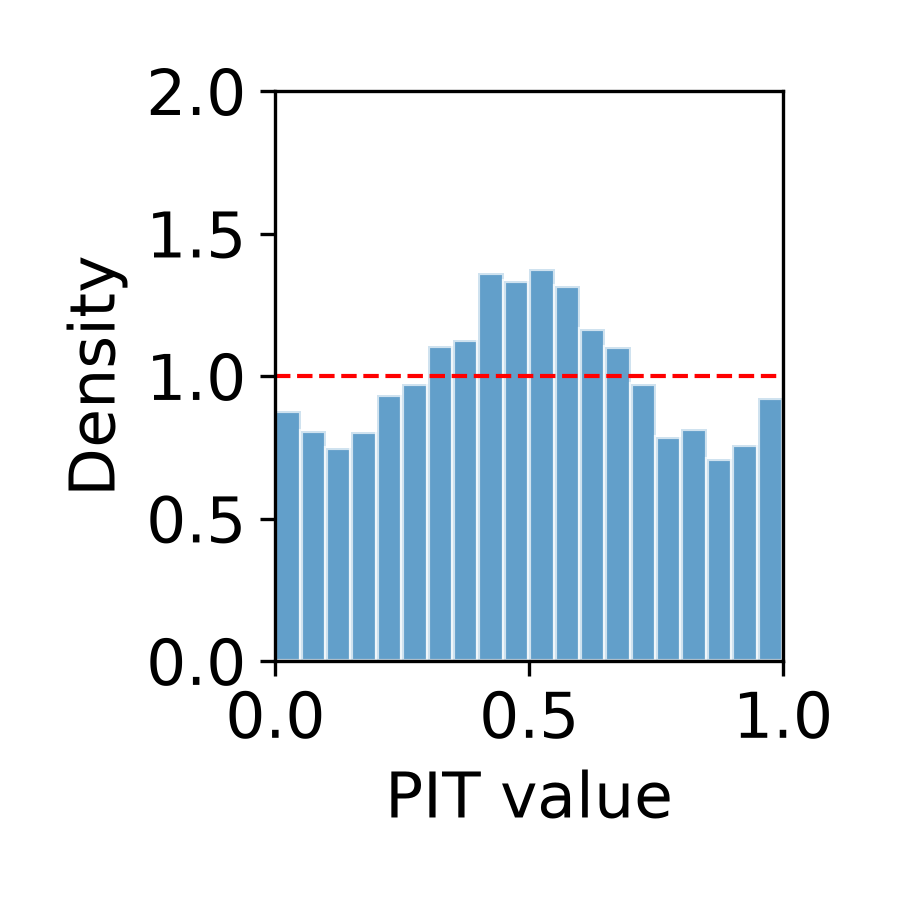}
        \caption{}
        \label{subfig:pit_cmaf}
    \end{subfigure}
    \hfill
    \begin{subfigure}[b]{0.24\textwidth}
        \centering
        \includegraphics[width=\linewidth]{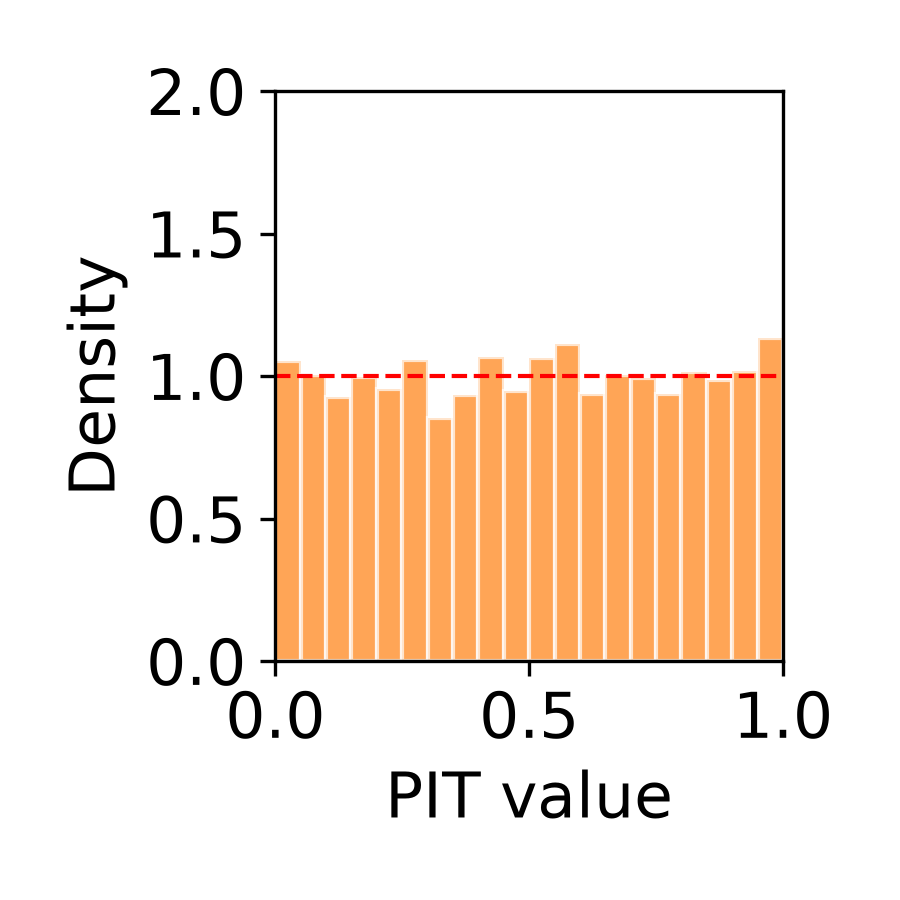}
        \caption{}
        \label{subfig:pit_cnsf}
    \end{subfigure}
    \hfill
    \begin{subfigure}[b]{0.24\textwidth}
        \centering
        \includegraphics[width=\linewidth]{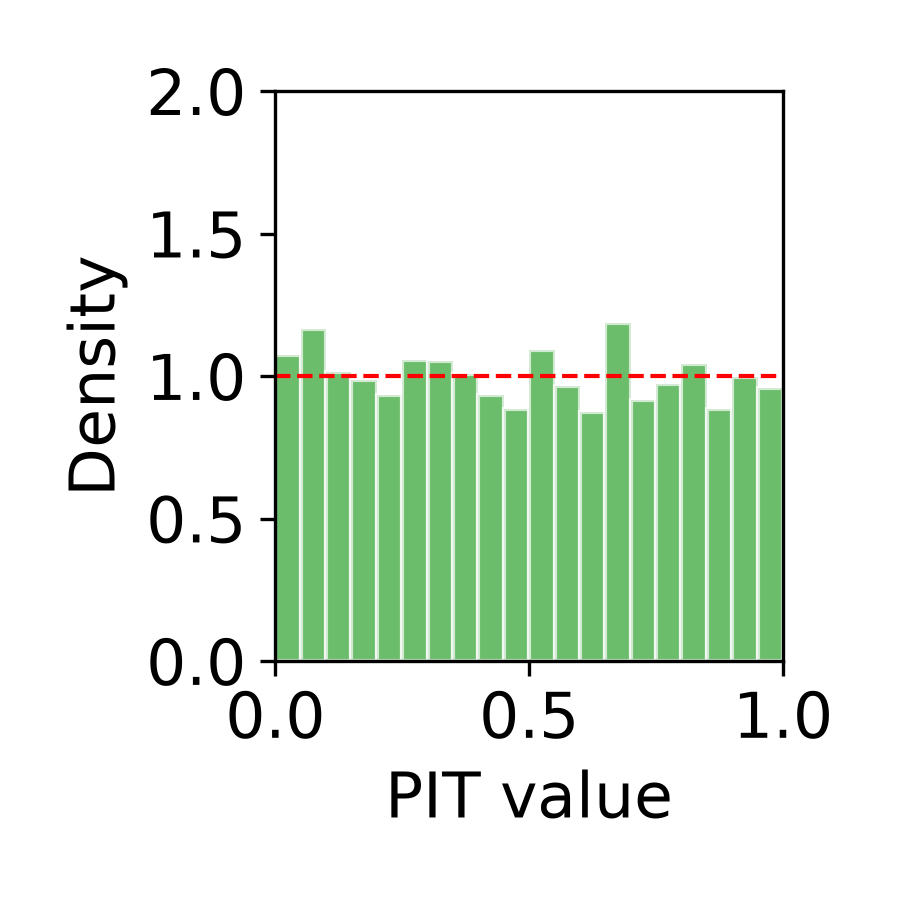}
        \caption{}
        \label{subfig:pit_cnaf}
    \end{subfigure}
    \hfill
    \begin{subfigure}[b]{0.24\textwidth}
        \centering
        \includegraphics[width=\linewidth]{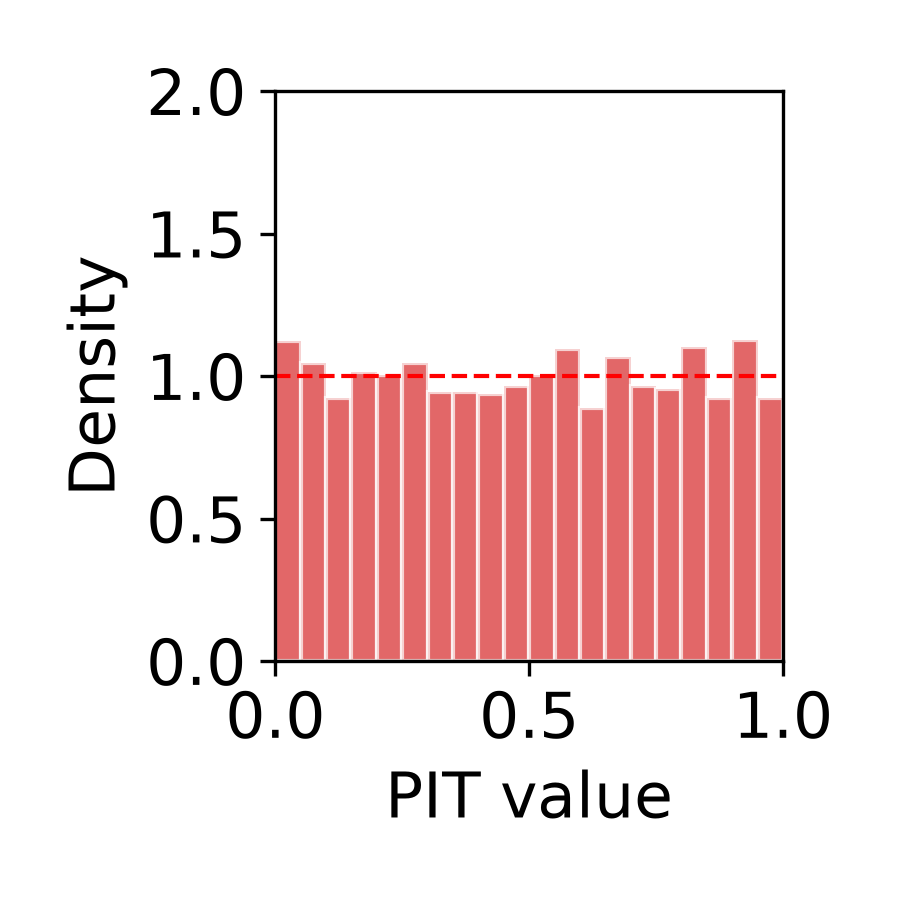}
        \caption{}
        \label{subfig:pit_bnaf}
    \end{subfigure}
    
    \begin{subfigure}[b]{0.24\textwidth}
        \centering
        \includegraphics[width=\linewidth]{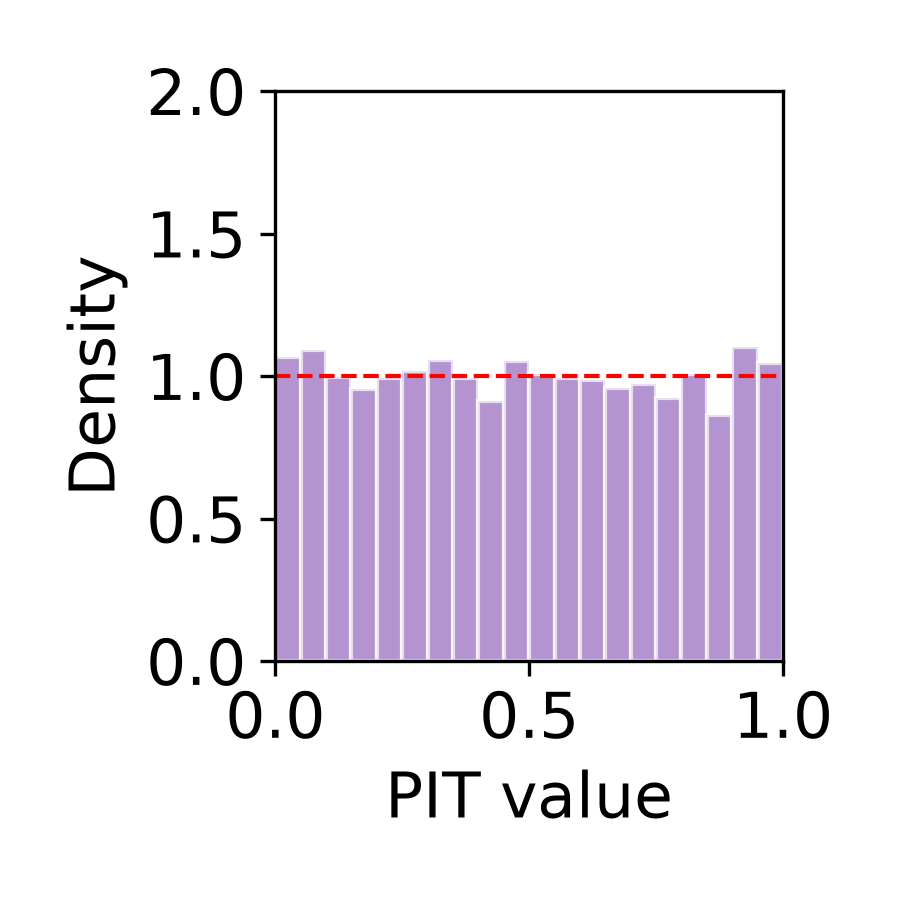}
        \caption{}
        \label{subfig:pit_ccnf}
    \end{subfigure}
    \hfill
    \begin{subfigure}[b]{0.24\textwidth}
        \centering
        \includegraphics[width=\linewidth]{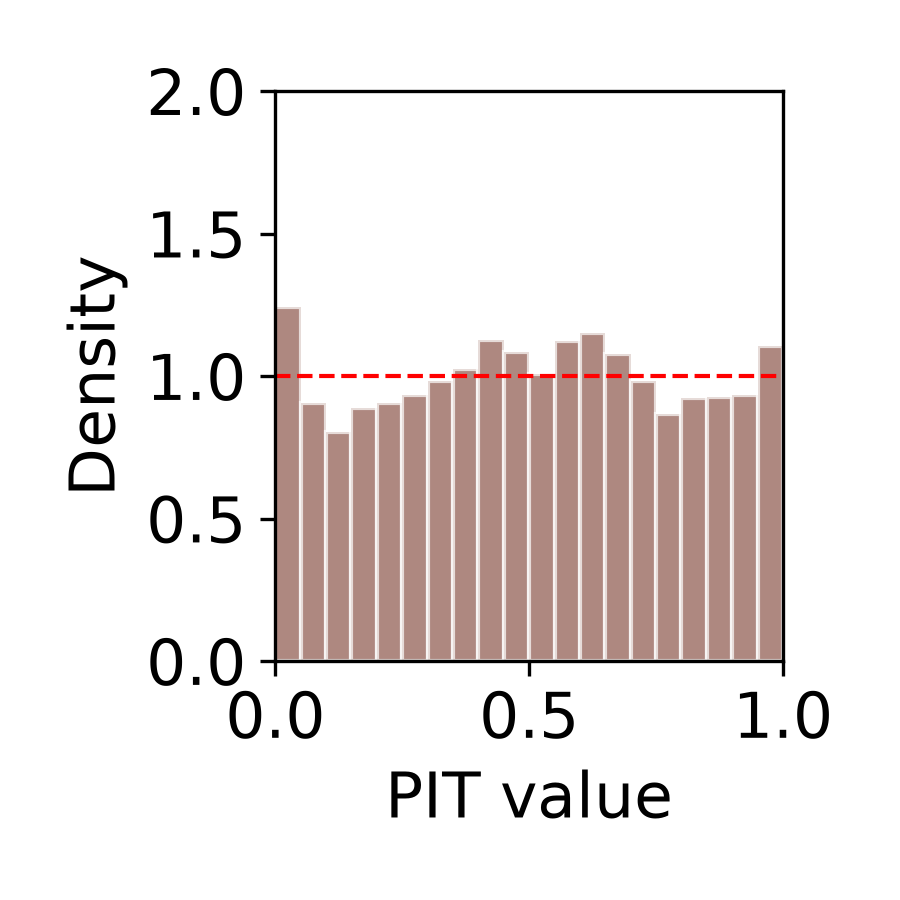}
        \caption{}
        \label{subfig:pit_gmm}
    \end{subfigure}
    \hfill
    \begin{subfigure}[b]{0.24\textwidth}
        \centering
        \includegraphics[width=\linewidth]{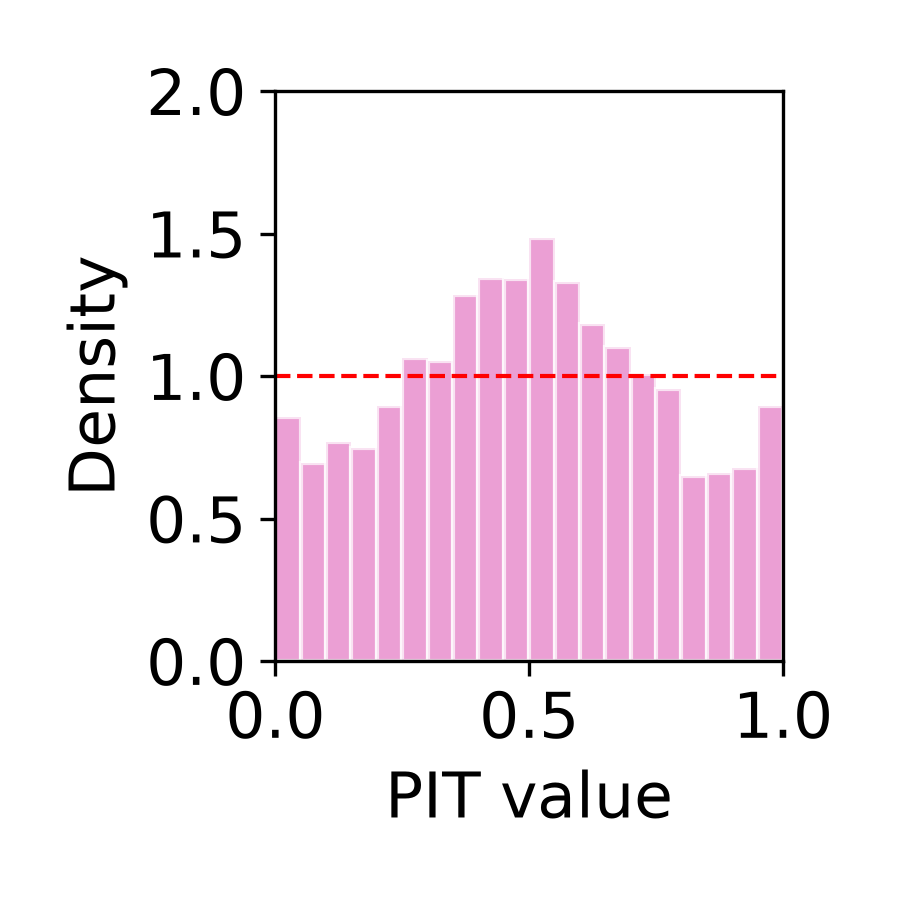}
        \caption{}
        \label{subfig:pit_clr}
    \end{subfigure}
    \hfill % dummy figure for alignment
    \begin{subfigure}[b]{0.24\textwidth}
    \phantom{\includegraphics[width=\linewidth]{image/fig3_pit_clr_combined.png}}
    \caption*{}
\end{subfigure}
    
    \caption{PIT on five test datasets. PIT density closer to uniform distribution (marked by dashed red lines) indicates better predictive performance. (a) MAF, (b) NSF, (c) NAF, (d) block-NAF, (e) CNF, (f) GMM and (g) linear regression.}
    \label{fig:pit}
\end{figure}

Table~\ref{tab:sex_group_results} and Figure~\ref{fig:cll_crps} summarise model performance across five folds, where higher CLL and lower CRPS indicate better performance. Linear regression, GMM, and MAF consistently showed the worst performance. Among the remaining models, CNF showed the best performance in both CLL and CRPS. Therefore, CNF was selected as the benchmark model for the prediction simulation in Section~\ref{subsec:risk_pred}.  Figure~\ref{fig:pit} presents PIT values, where density closer to the uniform distribution (marked by dashed red lines in the figures) indicates better predictive performance. MAF and linear regression deviated most from uniformity, while the other five models produced distributions close to uniform. 

\begin{table}[htbp]
\centering
\caption{Summary of model performance across five folds for the combined cohort. Values are reported as mean $\pm$ standard deviation. Higher CLL and lower CRPS indicate better performance.}
\label{tab:sex_group_results}
\begin{tabular}{lcc}
\toprule
Model & Test CLL & Test CRPS \\
\midrule
MAF              & $-1.387 \pm 0.075$          & $0.523 \pm 0.029$          \\
NSF              & $-1.357 \pm 0.067$          & $0.517 \pm 0.027$          \\
NAF              & $-1.326 \pm 0.054$          & $0.518 \pm 0.029$          \\
Block-NAF             & $-1.318 \pm 0.053$          & $0.518 \pm 0.028$          \\
CNF              & $\mathbf{-1.315 \pm 0.054}$ & $\mathbf{0.516 \pm 0.028}$ \\
GMM              & $-1.342 \pm 0.057$          & $0.520 \pm 0.029$          \\
Linear regression               & $-1.409 \pm 0.070$          & $0.525 \pm 0.029$          \\
\bottomrule
\end{tabular}
\end{table}

\subsection{Risk prediction of aortic growth}\label{subsec:risk_pred}

\begin{figure}[H]
    \centering
        \begin{subfigure}[b]{0.48\textwidth}
        \centering
        \includegraphics[width=\linewidth]{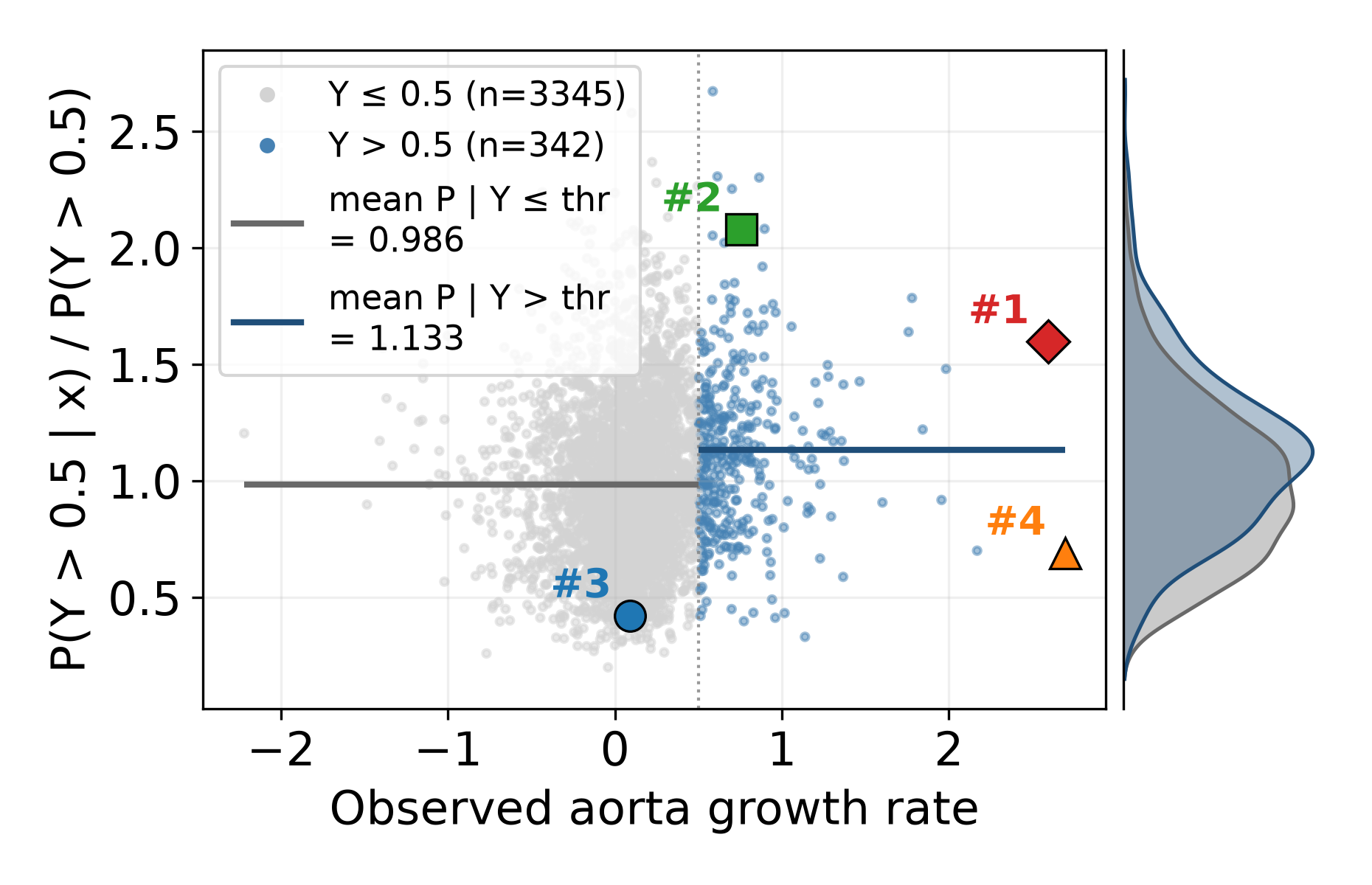}
        \caption{}
        \label{subfig:risk_scatter_thr0p5}
    \end{subfigure}
    \hfill
        \begin{subfigure}[b]{0.48\textwidth}
        \centering
        \includegraphics[width=\linewidth]{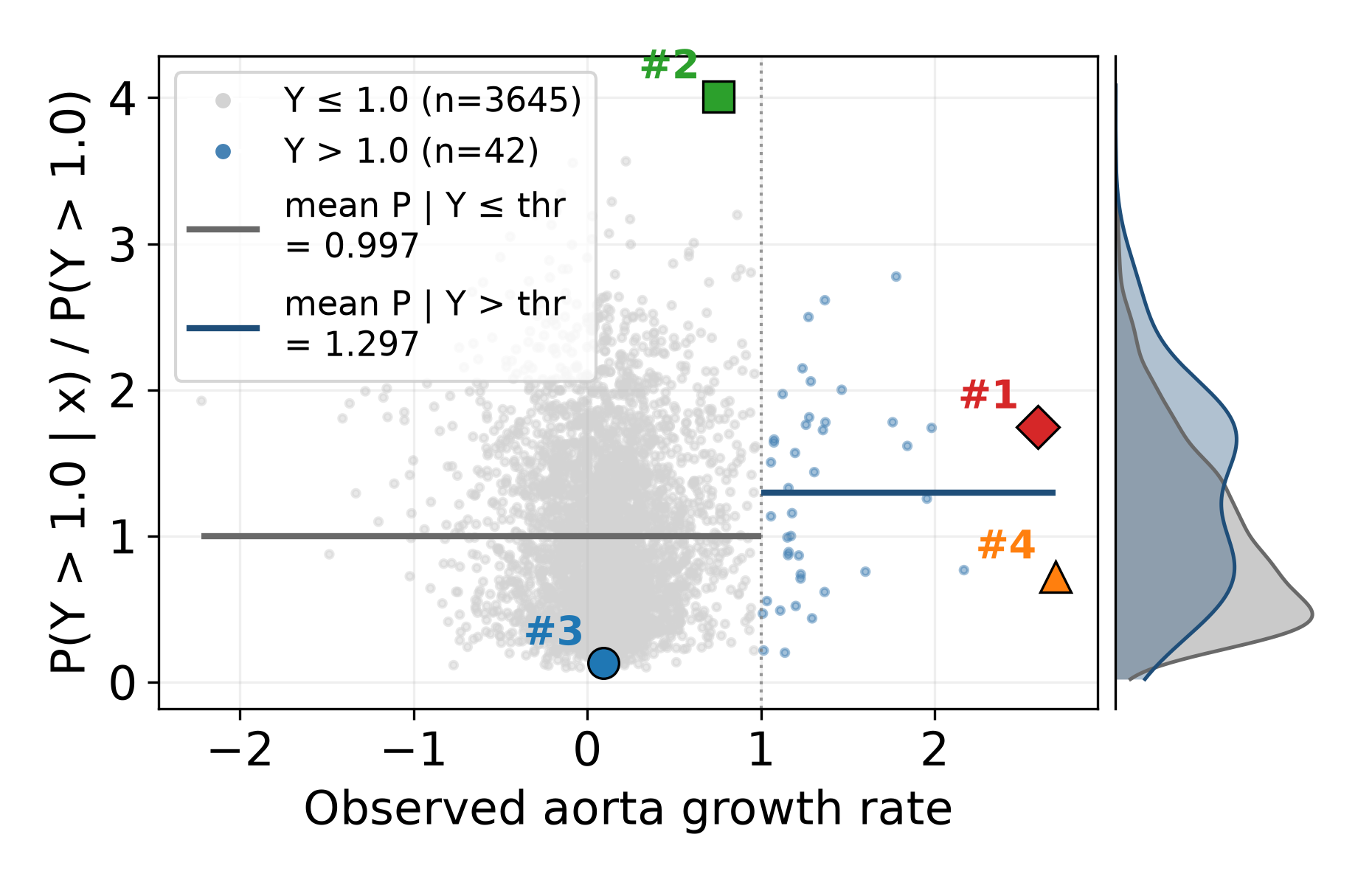}
        \caption{}
        \label{subfig:risk_scatter_thr1}
    \end{subfigure}
    
    \begin{subfigure}[b]{0.48\textwidth}
        \centering
        \includegraphics[width=\linewidth]{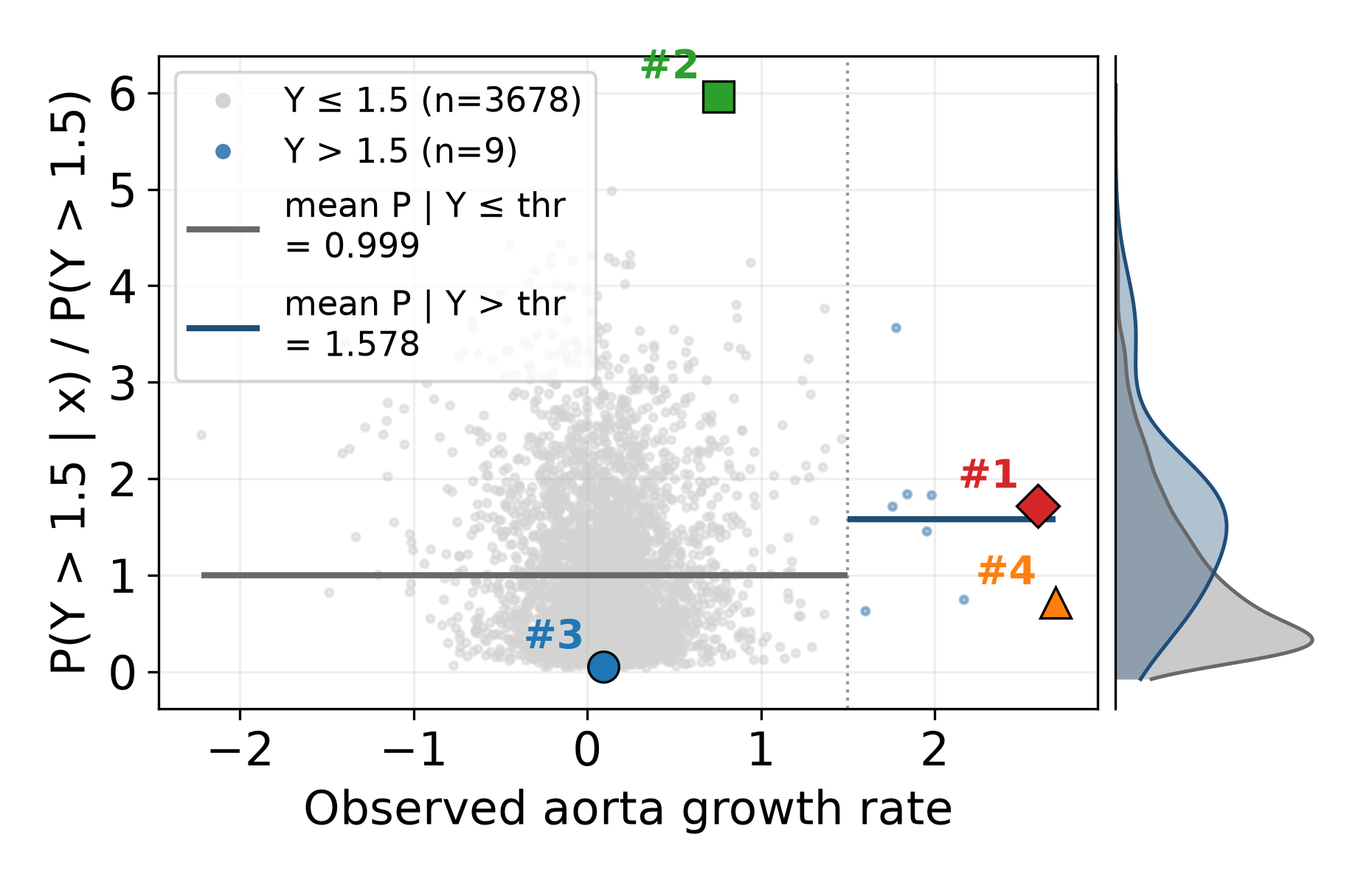}
        \caption{}
        \label{subfig:risk_scatter_thr1p5}
    \end{subfigure}
    \hfill
    \begin{subfigure}[b]{0.48\textwidth}
        \centering
        \includegraphics[width=0.85\linewidth]{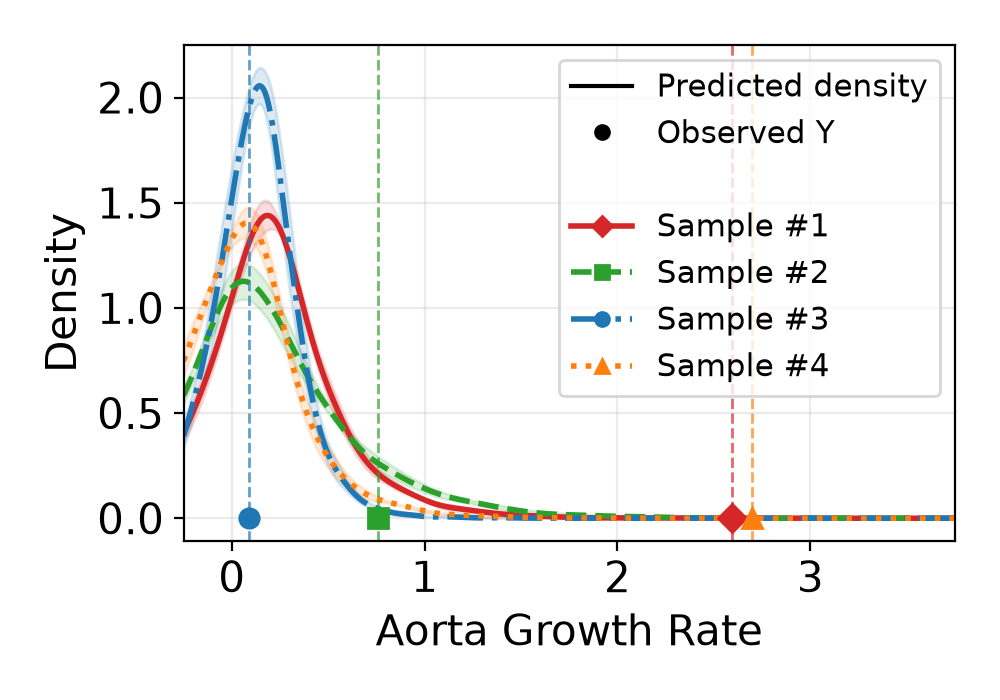}
        \caption{}
        \label{subfig:risk_pdf}
    \end{subfigure}
    
    \caption{Normalised exceedance probability, predicted by CNF, $P(Y> t \mid \bm{x}_i) / P(Y> t)$, with thresholds $t$. (a)--(c) Estimated normalised probability versus observed aortic diameter growth, computed from 100,000 MCS samples, with (a) $t=0.5\,\text{mm/year}$, (b) $t=1.0\,\text{mm/year}$, and (c) $t=1.5\,\text{mm/year}$. Grey and blue markers denote samples below and above the threshold, respectively. Horizontal bars compare the cohort means, and the right-hand panels compare the full distributions of predicted probabilities. Four selected samples are marked in each panel. (d) Predicted probability distributions for the selected samples.}
    \label{fig:risk}
\end{figure}

CNF was used to predict the probabilities of exceedance $P(Y> t \mid \bm{x}_i)$ given a threshold $t$. Figures~\ref{subfig:risk_scatter_thr0p5}--\ref{subfig:risk_scatter_thr1p5} present normalised probabilities $P(Y> t \mid \bm{x}_i)$ / $P(Y> t)$ for three exceedance thresholds, 0.5\,mm/year, 1.0\,mm/year, and 1.5\,mm/year. The marginal probability $P(Y> t)$ was computed as the mean of the predicted probabilities over the samples, yielding $9.12\cdot 10^{-2}$, $1.26\cdot 10^{-2}$, and $2.00\cdot 10^{-3}$ for the three thresholds. Grey and blue markers denote samples below and above the threshold, respectively. Horizontal bars compare cohort means, while the right-hand panels compare the distributions of the normalised probabilities. Across all thresholds, the normalised predicted probability was higher for the exceeded cohort, as desired. Specifically, as indicated in Figure~\ref{subfig:risk_scatter_thr0p5}--\ref{subfig:risk_scatter_thr1p5}, the normalised probabilities of the non-exceeded and the exceeded cohorts were 0.986 and 1.133, 0.997 and 1.297, and 0.999, and 1.578, for thresholds $t=0.5$, 1.0, and 1.5, respectively. The gap, however, was small relative to the spread of predicted probabilities. This suggests that additional unmodelled factors shape the risk and motivates the inclusion of further covariates in future work.

On the other hand, the absolute predicted probabilities at the two higher thresholds remained low even for the exceeded cohort, with cohort means of 0.016 at 1.0\,mm/year and 0.003 at 1.5\,mm/year. This reflects the scarcity of high-growth samples in the dataset, as evident from the small number of blue markers in Figures~\ref{subfig:risk_scatter_thr1} and \ref{subfig:risk_scatter_thr1p5}, and indicates a need for more data in the tail region.

To illustrate predictions at the individual level, four samples are highlighted in Figures~\ref{subfig:risk_scatter_thr0p5}--\ref{subfig:risk_scatter_thr1p5}. Samples~\#1 and \#4 had high observed growth (2.59\,mm/year and 2.69\,mm/year), whereas Samples~\#2 and \#3 had low observed growth (0.76\,mm/year and 0.09\,mm/year). Samples~\#1 and \#2 were predicted with higher probabilities of exceedance than the marginal probability, while Samples~\#3 and \#4 were predicted with lower values; this trend was consistent across all thresholds. Their profiles are summarised in Table~\ref{tab:sample_profiles} and predicted probability distributions shown in Figure~\ref{subfig:risk_pdf}. The distributions show that the exceedance probability is determined by both the mean and the spread, latter representing prediction uncertainty.

% --- Table: sample Profiles ---
\begin{table}[htbp]
\centering
\caption{Selected sample profiles and CNF-predicted aortic diameter growth.}
\label{tab:sample_profiles}
\small
\begin{tabular}{@{}lcccccccc@{}}
\toprule
& \makecell[c]{Observation/\\[-5pt]Prediction}
& \makecell[c]{Age\\[-5pt](yr)}
& \makecell[c]{BSA\\[-5pt](m$^2$)}
& \makecell[c]{Dist.\\[-5pt]($10^{-3}$ mmHg$^{-1}$)} 
& \makecell[c]{Min.\ Area\\[-5pt](mm$^2$)}
& \makecell[c]{$y_{\mathrm{obs}}$\\[-5pt](mm/y)} 
& \makecell[c]{$\hat{\mu}$\\[-5pt](mm/y)} 
& \makecell[c]{$\hat{\sigma}$\\[-5pt](mm/y)} \\
\midrule
Sample \#1 & High/High  & 68 & 1.87 & 3.09 & 458.8  & 2.59 & 0.19 & 0.35 \\
Sample \#2 & Low/High   & 72 & 2.57 & 3.06 & 516.4  & 0.76 & 0.18 & 0.45 \\
Sample \#3 & Low/Low    & 49 & 1.53 & 3.36 & 238.2  & 0.09 & 0.12 & 0.23 \\
Sample \#4 & High/Low   & 54 & 1.86 & 1.71 & 496.4  & 2.69 & 0.01 & 0.36 \\
\bottomrule
\end{tabular}
\end{table}

\subsection{Relationship between predicted risk and covariates}
\begin{figure}[H]
% figures generated by:
% python plot_exceedance_covariate.py --csv results_cond_combined_desc/figures/exceedance_threshold_ccnf_thr0p5_combined.csv results_cond_combined_desc/figures/exceedance_threshold_ccnf_thr1_combined.csv results_cond_combined_desc/figures/exceedance_threshold_ccnf_thr1p5_combined.csv --feature all --separate
    \centering
    \begin{subfigure}[b]{0.48\textwidth}
        \centering
        \includegraphics[width=0.8\linewidth]{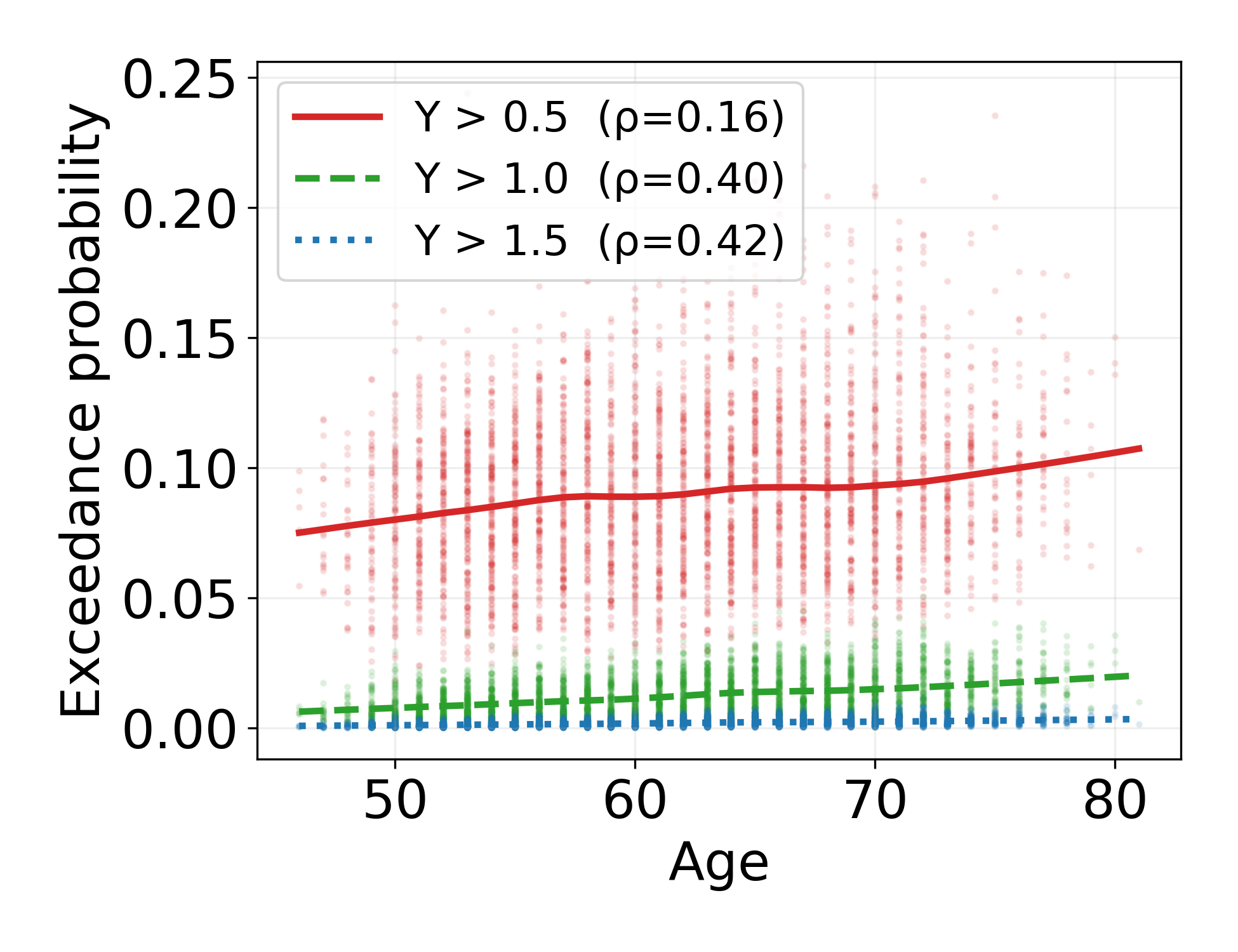}
        \caption{}
        \label{subfig:cov_age}
    \end{subfigure}
    \hfill
    \begin{subfigure}[b]{0.48\textwidth}
        \centering
        \includegraphics[width=0.8\linewidth]{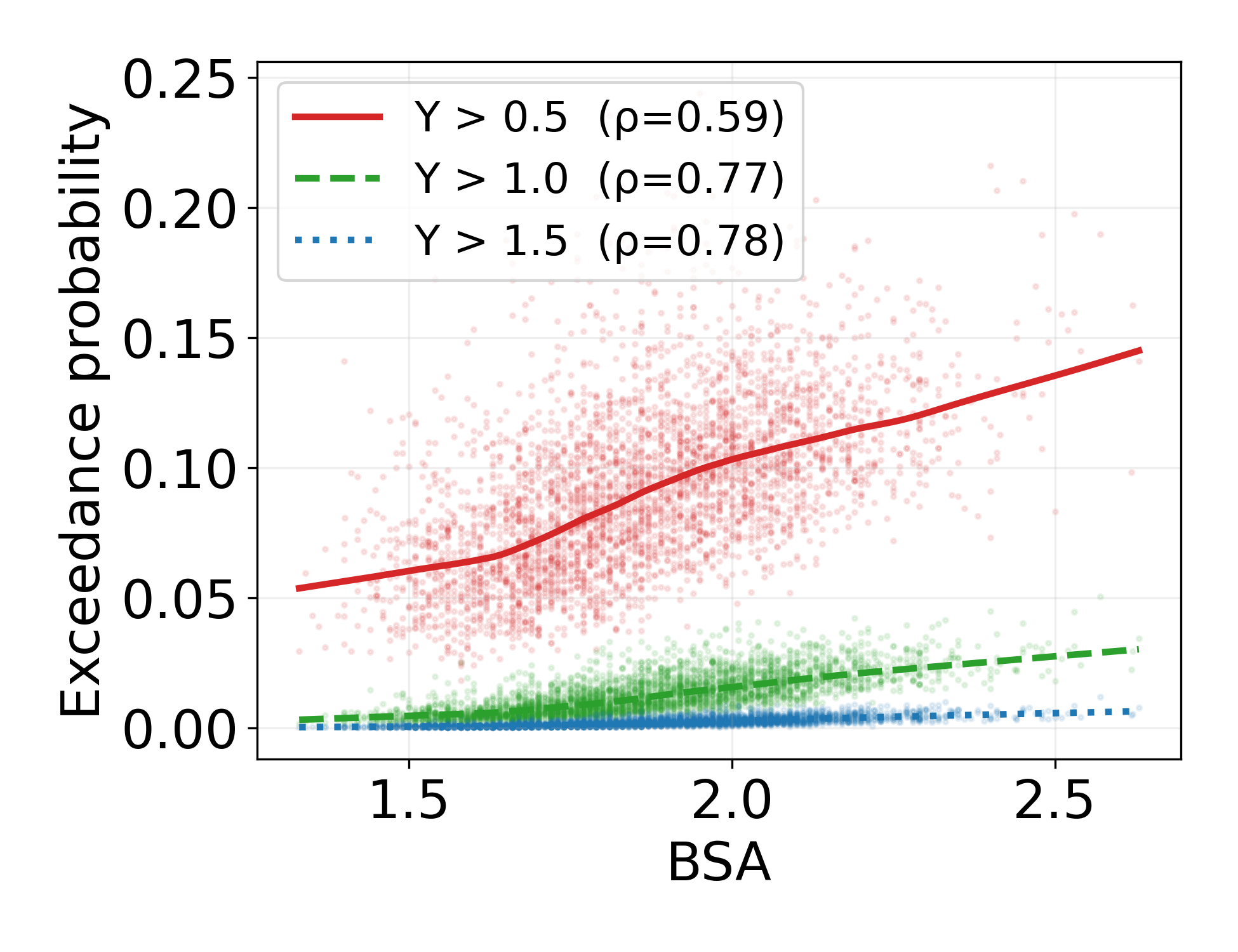}
        \caption{}
        \label{subfig:cov_bsa}
    \end{subfigure}
    
    \begin{subfigure}[b]{0.48\textwidth}
        \centering
        \includegraphics[width=0.8\linewidth]{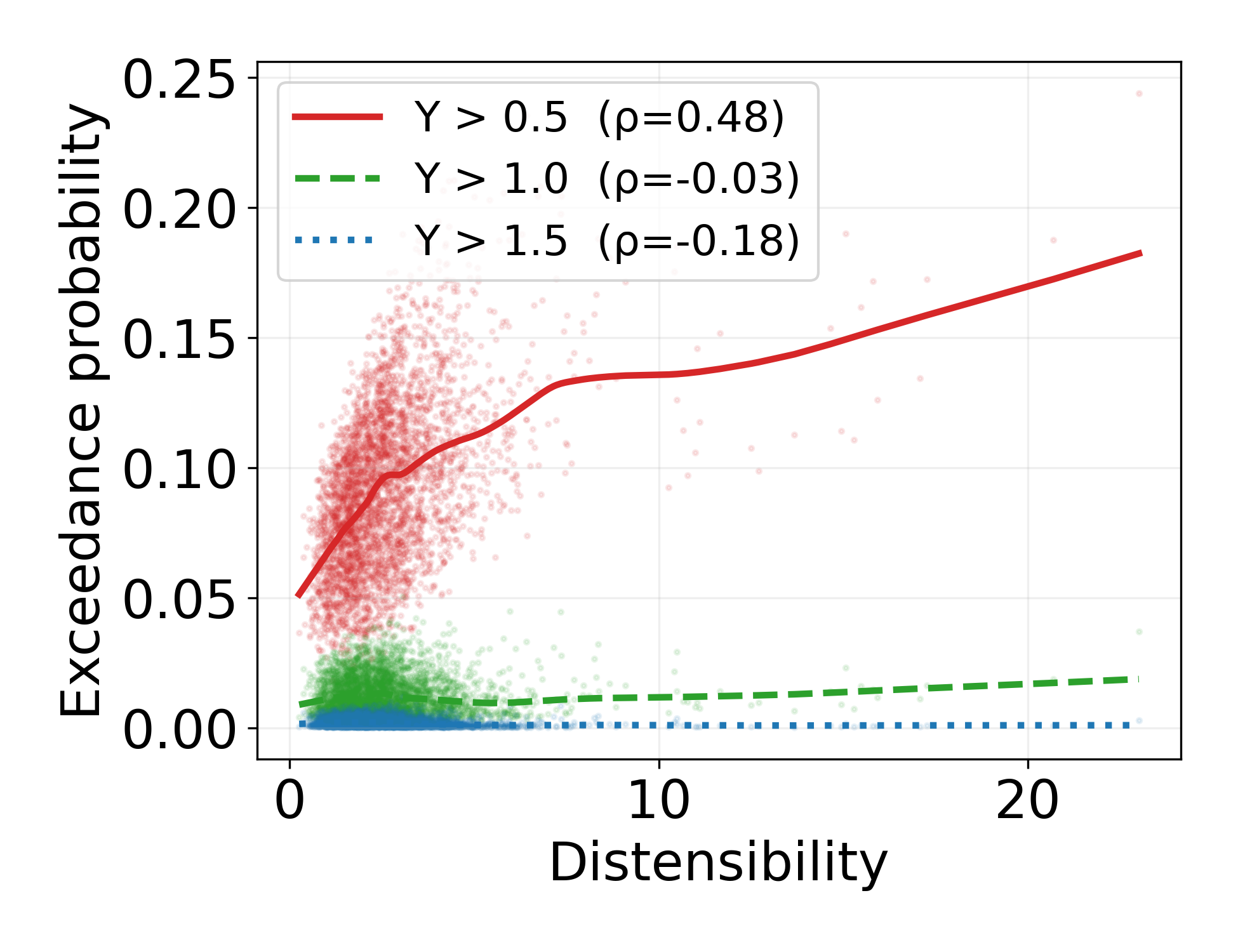}
        \caption{}
        \label{subfig:cov_dist}
    \end{subfigure}
    \hfill
    \begin{subfigure}[b]{0.48\textwidth}
        \centering
        \includegraphics[width=0.8\linewidth]{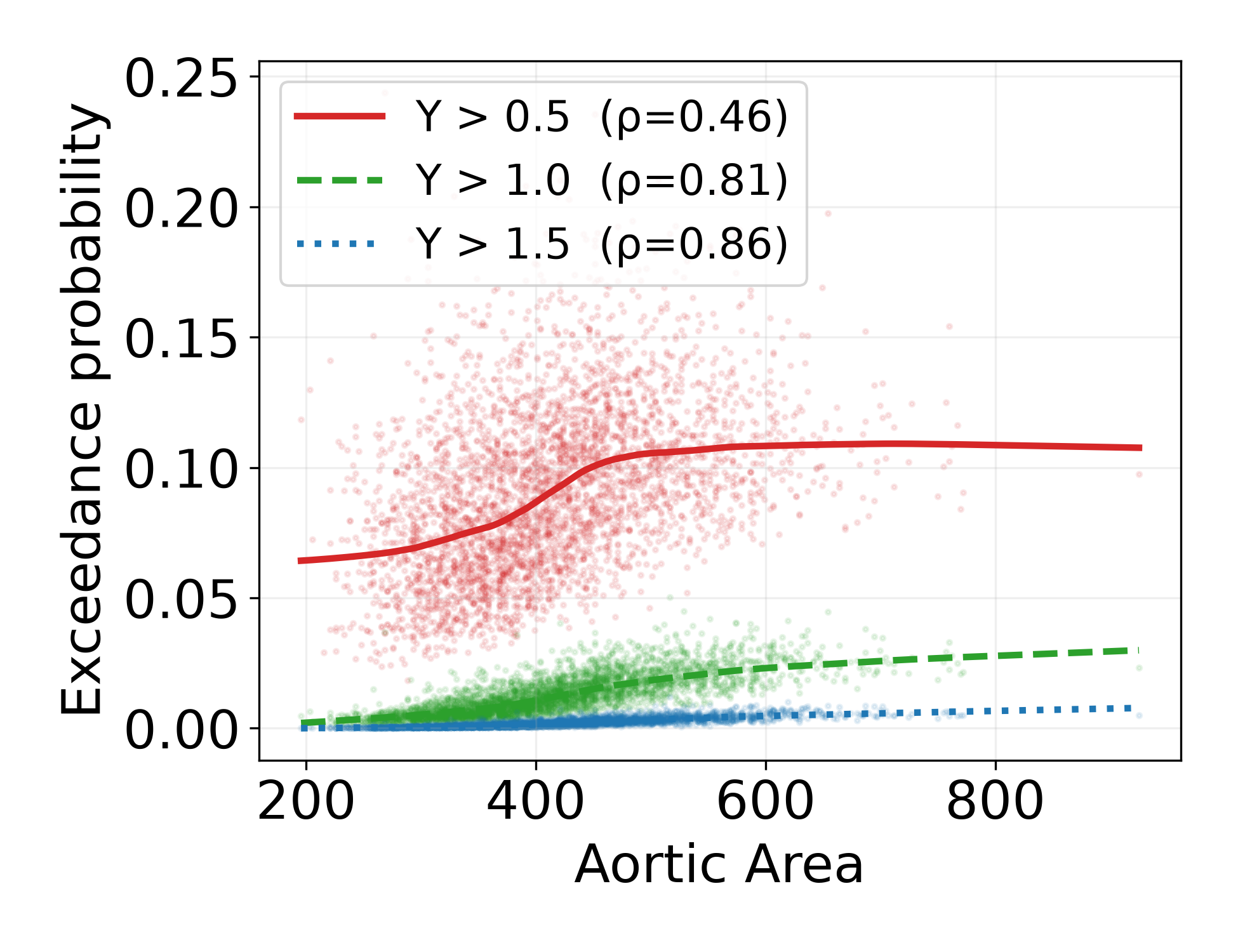}
        \caption{}
        \label{subfig:cov_area}
    \end{subfigure}
    
    \caption{Distributions of predicted exceedance probabilities of the samples, with respect to covariates (a) age, (b) BSA, (c) distensibility, and (d) aortic area.  Solid red, dashed green, and dotted black lines represent the probabilities for thresholds 0.5, 1.0, and 1.5, respectively.}
    \label{fig:covariate}
\end{figure}

Figure~\ref{fig:covariate} examines general trends by plotting the estimated exceedance
probabilities against four covariates---age, BSA, distensibility, and aorta
area. The general trends are captured by locally weighted scatterplot smoothing (LOWESS), shown as red lines. Age and BSA displayed positive correlations at all
thresholds. Distensibility showed positive correlations at 0.5\,mm/year and 1.0\,mm/year
but no clear trend at 1.5\,mm/year. Aortic area showed the opposite pattern, with
no clear trend at 0.5\,mm/year and an increasingly positive trend at higher thresholds.
These threshold-dependent patterns reflect the nonlinear relationships learned by CNF.

To further investigate the learned relationships with distensibility and aortic
area, their Spearman's rank correlations with the predicted exceedance probabilities are
summarised in Table~\ref{tab:spearmanr_prob_cov}. Distensibility showed a positive
correlation of 0.481 with $P(Y>0.5\text{\,mm/year})$, a negligible correlation of
$-0.031$ with $P(Y>1.0\text{\,mm/year})$, and a negative correlation of $-0.176$ with
$P(Y>1.5\text{\,mm/year})$. Aortic area showed a moderate positive correlation of
0.459 with $P(Y>0.5\text{\,mm/year})$, increasing to 0.814 and 0.863 with
$P(Y>1.0\text{\,mm/year})$ and $P(Y>1.5\text{\,mm/year})$, respectively.

\begin{figure}[h!]
    \centering
    \begin{subfigure}[b]{0.32\textwidth}
        \centering
        \includegraphics[width=\linewidth]{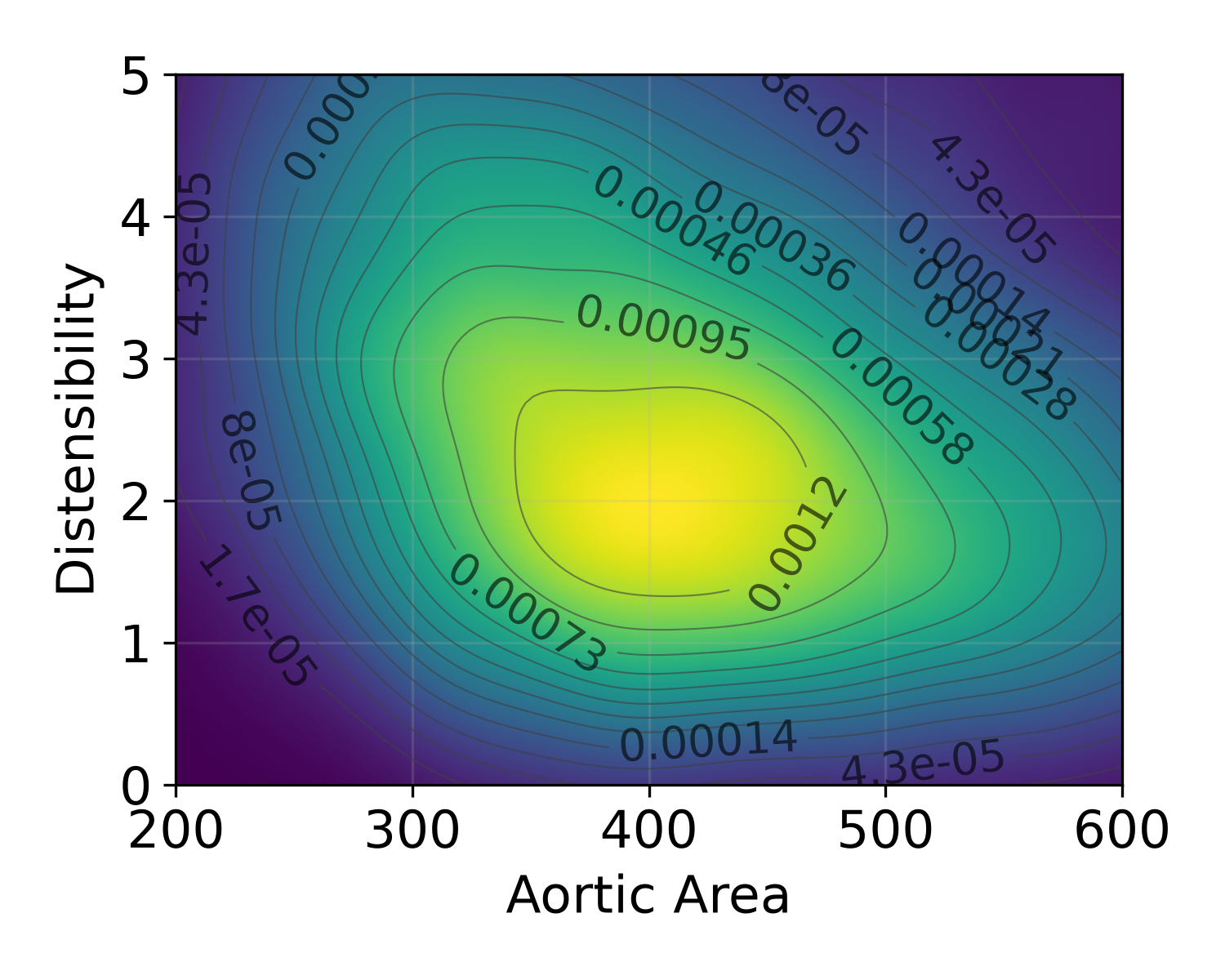}
        \caption{}
        \label{subfig:con_pop}
    \end{subfigure}
    \hfill % dummy figure for alignment
    \begin{subfigure}[b]{0.32\textwidth}
        \phantom{\includegraphics[width=\linewidth]{image/exceedance_threshold_ccnf_thr1p5_combined_contour_population.png}}
        \caption*{}
    \end{subfigure}
    \hfill % dummy figure for alignment
    \begin{subfigure}[b]{0.32\textwidth}
        \phantom{\includegraphics[width=\linewidth]{image/exceedance_threshold_ccnf_thr1p5_combined_contour_population.png}}
        \caption*{}
    \end{subfigure}

    \begin{subfigure}[b]{0.32\textwidth}
        \centering
        \includegraphics[width=\linewidth]{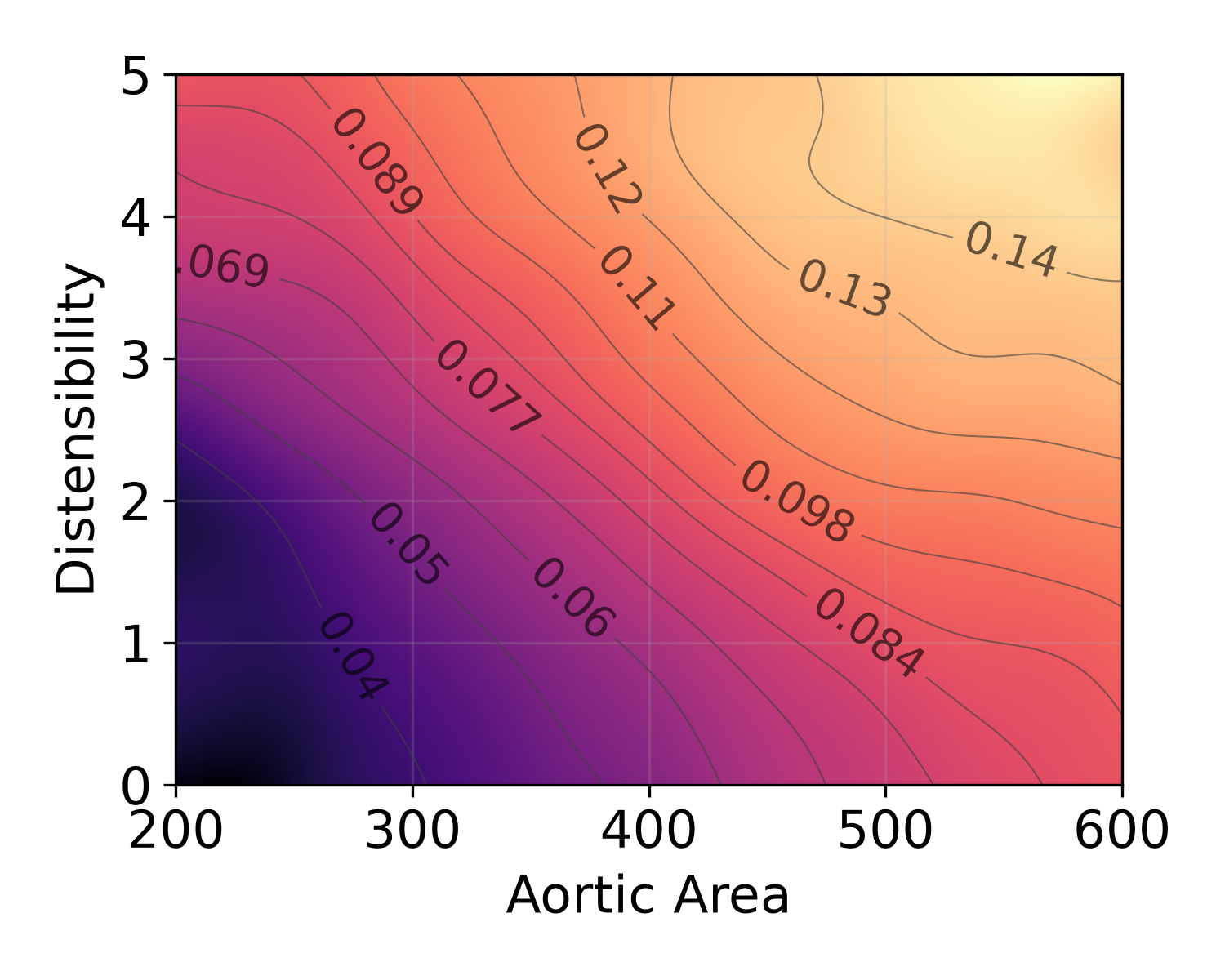}
        \caption{}
        \label{subfig:con_exc_thr0p5}
    \end{subfigure}
    \hfill
    \begin{subfigure}[b]{0.32\textwidth}
        \centering
        \includegraphics[width=\linewidth]{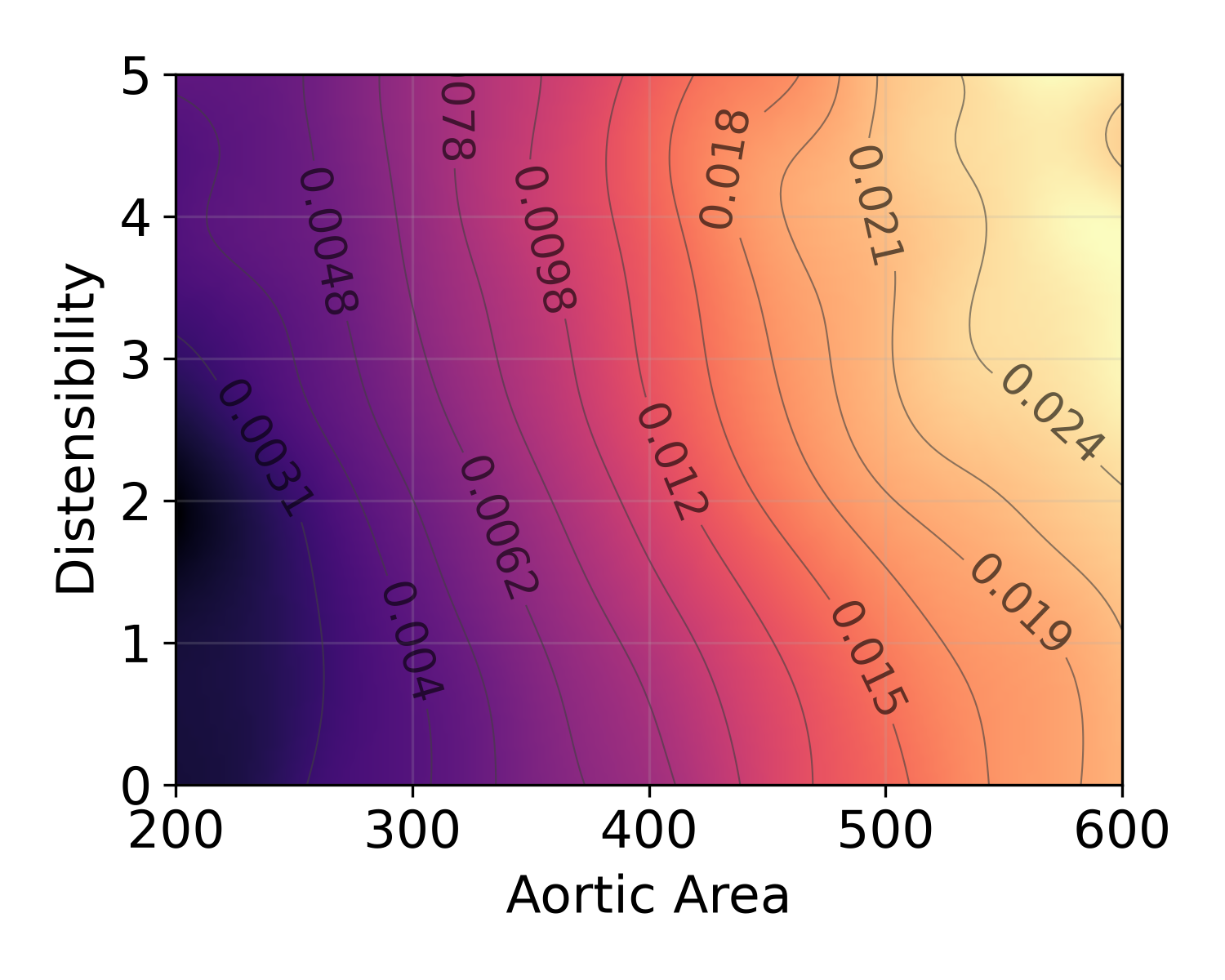}
        \caption{}
        \label{subfig:con_exc_thr1}
    \end{subfigure}
    \hfill
    \begin{subfigure}[b]{0.32\textwidth}
        \centering
        \includegraphics[width=\linewidth]{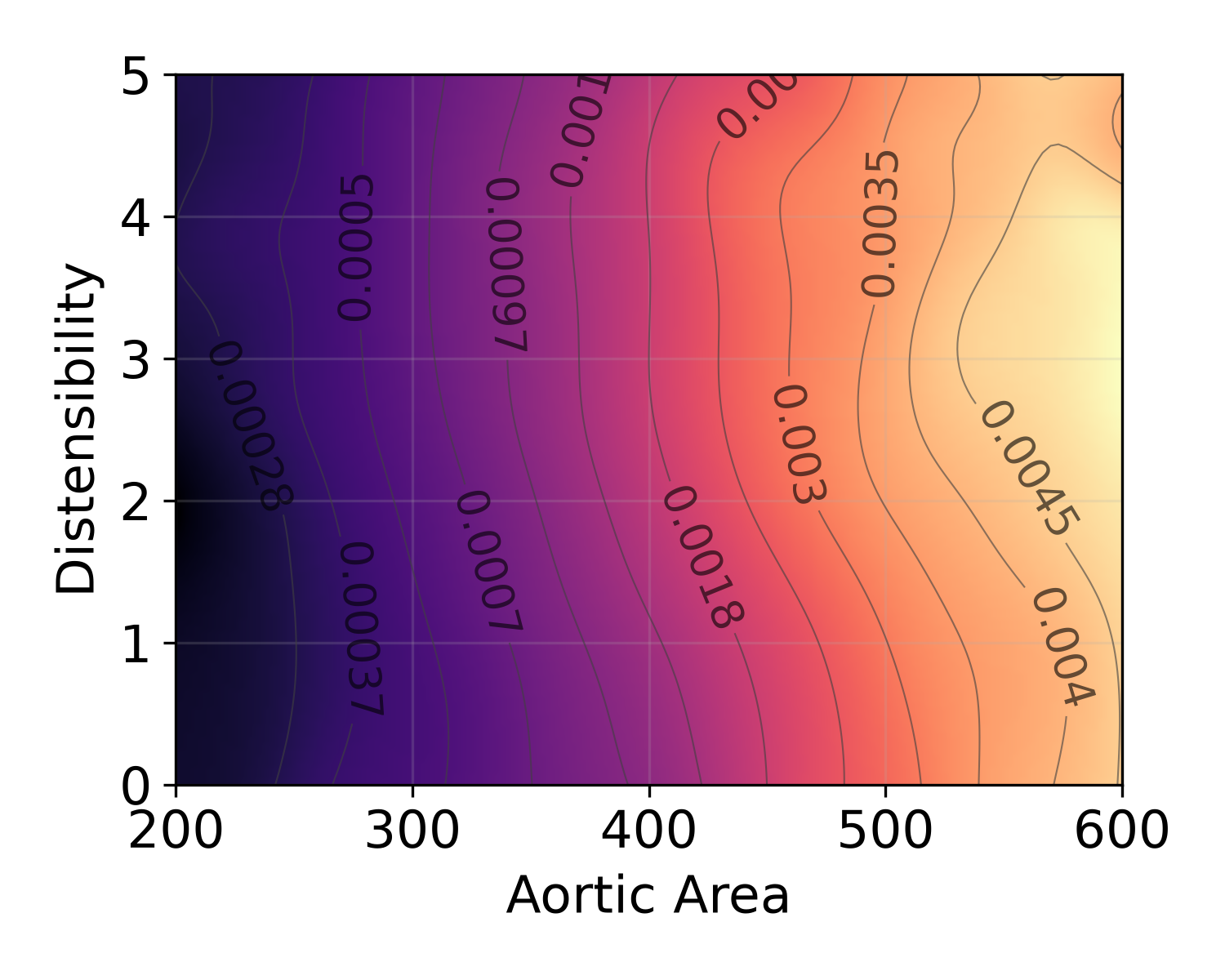}
        \caption{}
        \label{subfig:con_exc_thr1p5}
    \end{subfigure}
    
    \begin{subfigure}[b]{0.32\textwidth}
        \centering
        \includegraphics[width=\linewidth]{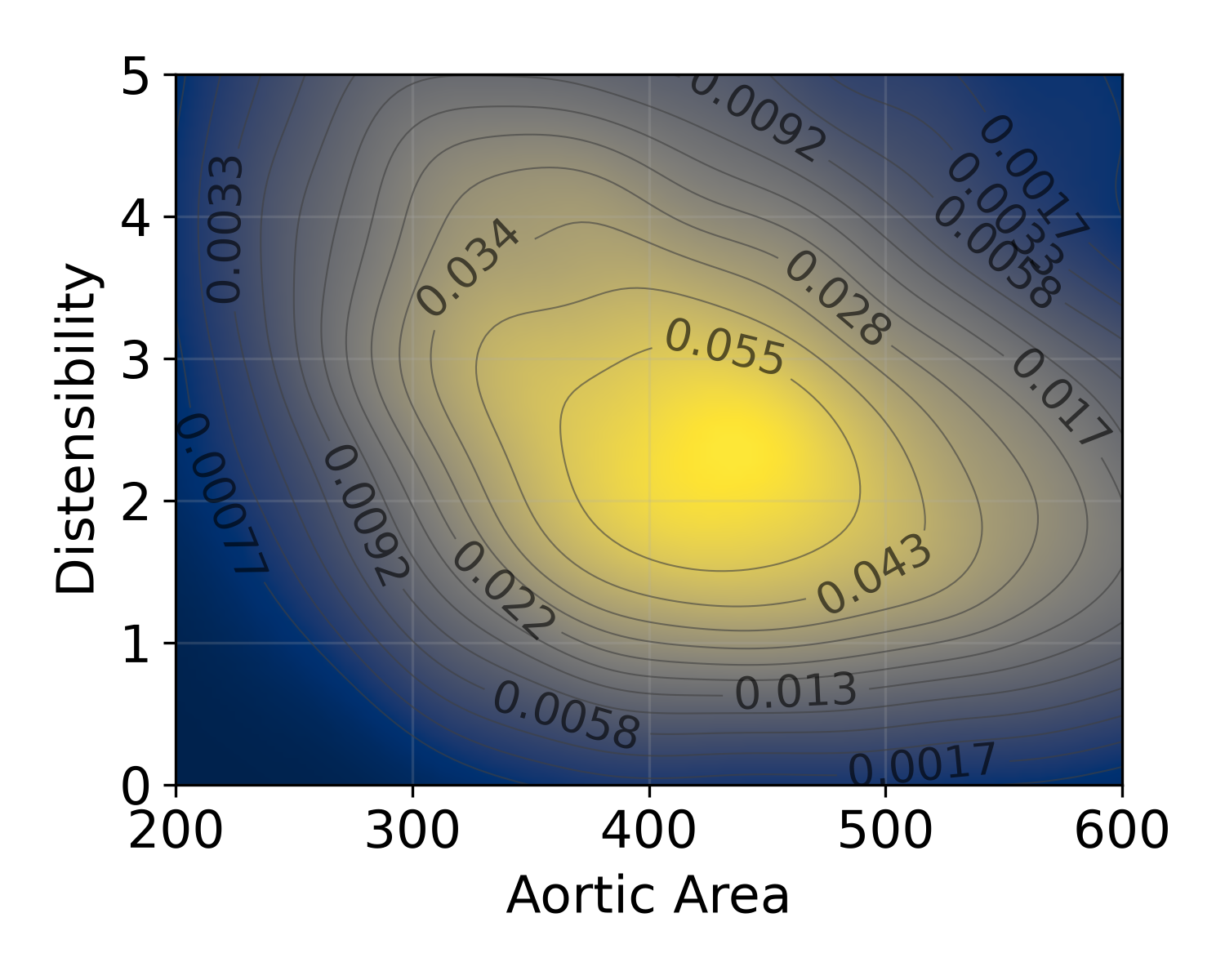}
        \caption{}
        \label{subfig:con_exp_thr0p5}
    \end{subfigure}
    \hfill
    \begin{subfigure}[b]{0.32\textwidth}
        \centering
        \includegraphics[width=\linewidth]{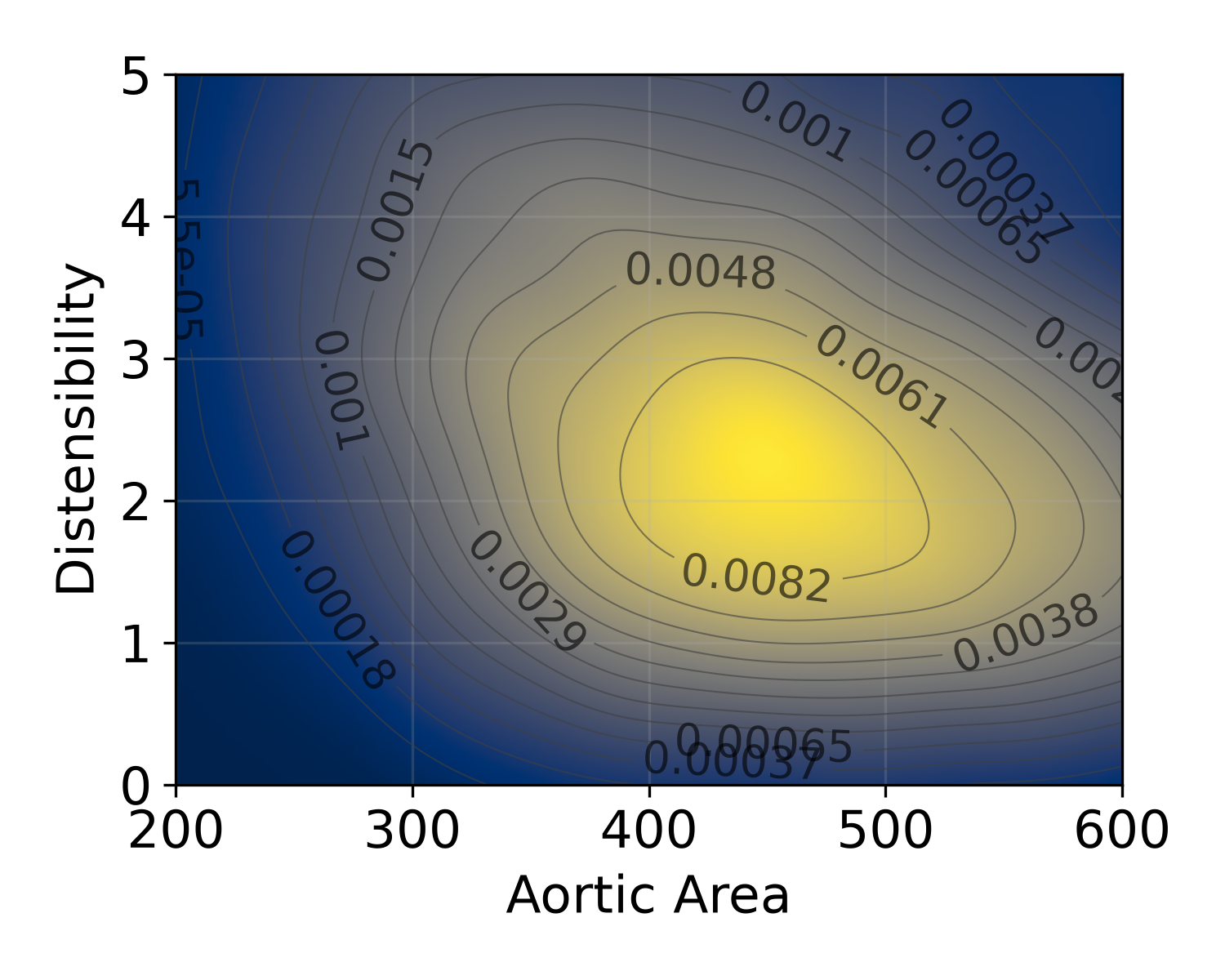}
        \caption{}
        \label{subfig:con_exp_thr1}
    \end{subfigure}
    \hfill
    \begin{subfigure}[b]{0.32\textwidth}
        \centering
        \includegraphics[width=\linewidth]{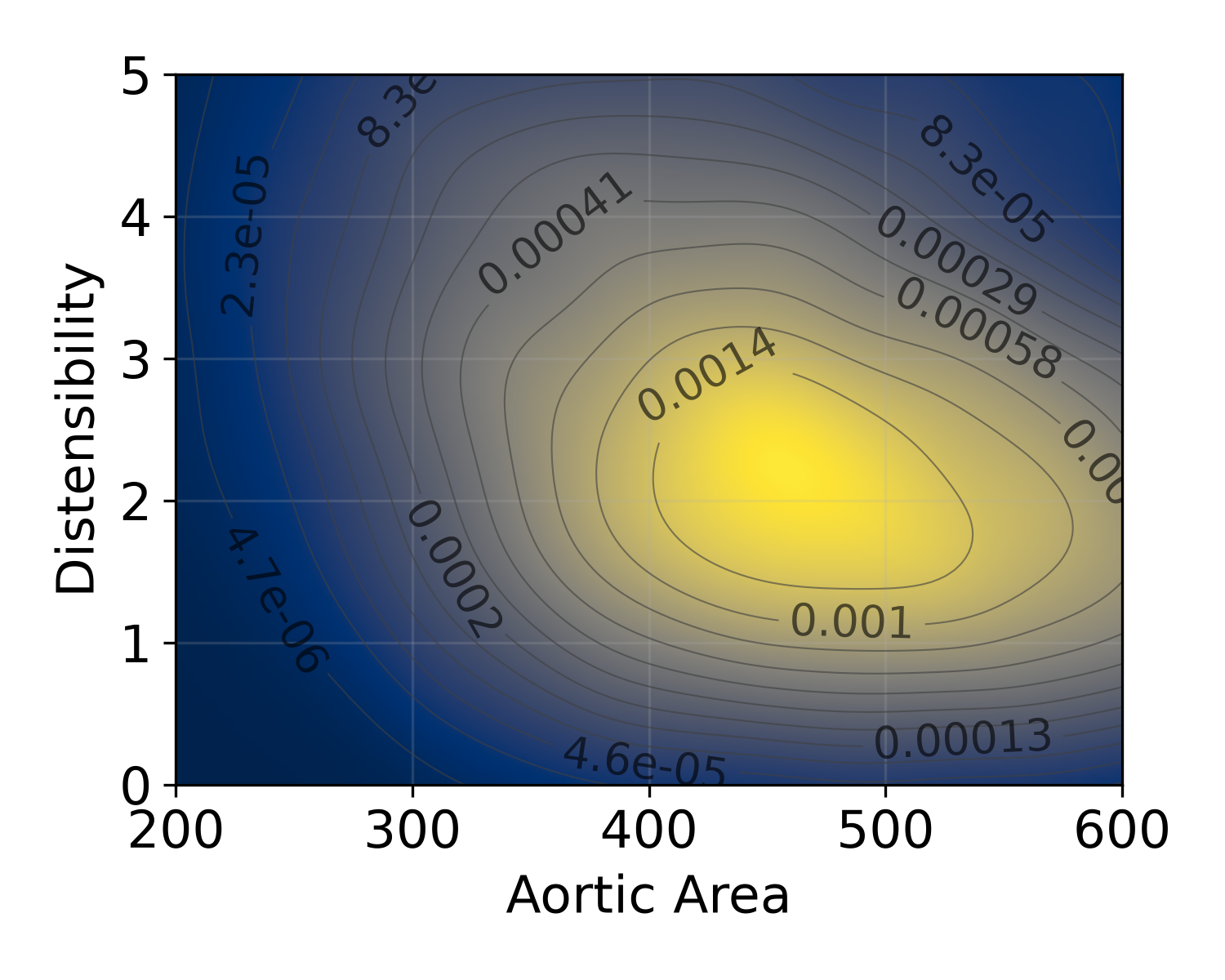}
        \caption{}
        \label{subfig:con_exp_thr1p5}
    \end{subfigure}
    
    \caption{Distributions of population and predicted risk on the aortic area-distensibility plane. (a) population distribution, (b)-(d) predicted probability of exceedance, and (e)-(g) expected population of exceedance (=population x predicted probability). Thresholds are (b), (e) 0.5 mm/year, (c), (f) 1.0 mm/year, and (d), (g) 1.5 mm/year.}
    \label{fig:exc_dist}
\end{figure}

Since the aortic size and distensibility are negatively correlated, the predicted probability should be viewed as simultaneously dependent on both. Thus, Figure~\ref{fig:exc_dist} illustrates the distributions of population and predicted risk
on the aortic area--distensibility plane. Figure~\ref{subfig:con_pop} shows that
the majority of the population was concentrated in the central region, with the two
covariates exhibiting a mildly negative correlation. The distributions of predicted
exceedance probabilities for thresholds 0.5\,mm/year, 1.0\,mm/year, and 1.5\,mm/year
are shown in Figures~\ref{subfig:con_exc_thr0p5}--\ref{subfig:con_exc_thr1p5}. The
high-probability region lied in the upper-right quadrant (large aortic area, high
distensibility) and shifted toward the lower-right quadrant (large aortic area,
low distensibility) as the threshold increased, consistent with the decreasing
correlation. This suggests that for the at-risk group, the combination of a large aortic area and low distensibility may be the most critical.
Figures~\ref{subfig:con_exp_thr0p5}--\ref{subfig:con_exp_thr1p5} show the expected
population exceeding each threshold, computed as the product of the population
distribution and the predicted exceedance probability, for thresholds 0.5, 1.0, and
1.5\,mm/year, respectively. The peaks shifted progressively toward the lower-right
quadrant, with aortic area increasing and distensibility decreasing across three cases, from 435.3\,mm$^2$ and distensibility of $2.353\times10^{-3}$\,mmHg$^{-1}$ to 448.7\,mm$^2$ and $2.269 \times 10^{-3}$\,mmHg$^{-1}$, and finally to 458.8\,mm$^2$ and $2.227\times 10^{-3}$\,mmHg$^{-1}$. This indicates that high-risk individuals are disproportionately concentrated in
the region of large aortic area and low distensibility relative to the overall
population.

\begin{table}[htbp]
\centering
\caption{Spearman’s rank correlation coefficient of predicted probabilities of exceedance and selected covariates.}
\label{tab:spearmanr_prob_cov}
\begin{tabular}{lcc}
\toprule
Predicted probability & \makecell{Dist.d} & \makecell{Min. Area} \\
\midrule
$P(Y>0.5 \text{ mm/year})$ & $+0.481$ & $+0.459$          \\
$P(Y>1.0 \text{ mm/year})$ & $-0.031$ & $+0.814$          \\
$P(Y>1.5 \text{ mm/year})$ & $-0.176$ & $+0.863$          \\
\bottomrule
\end{tabular}
\end{table}

\section{Discussion}
\label{sec:discussion}

This study investigated whether the risk of rapid descending aortic diameter growth can be predicted from biometric measurements recorded at a preceding check-up, namely age, body surface area, distensibility, and aortic area. This question was addressed by leveraging the large imaging dataset newly available through UK Biobank. To capture the nonlinear relationships between these covariates and the aortic growth rate, conditional normalising flow models were employed. Several architectures---MAF, NSF, NAF, block-NAF, and CNF---were compared against linear regression and Gaussian mixture baselines. CNF achieved the best predictive performance across all evaluation metrics. A practical advantage of the normalising-flow framework is that, because it learns conditional distributions, the training data need not be representative of the target population.

Risk prediction was evaluated through exceedance probabilities at thresholds of 0.5\,mm/year, 1.0\,mm/year, and 1.5\,mm/year. CNF consistently assigned higher probabilities to the exceeded cohort, as desired, although the separation between cohorts was small and diminished at higher thresholds. The predicted probabilities generally increased with the four covariates, but the strength and presence of the trends varied with threshold, reflecting nonlinear relationships captured by the model. Notably, the risk prediction results suggest that high-risk individuals are disproportionately concentrated in the region of large aortic area and low distensibility relative to the overall population. This is an important finding which further adds to the growing evidence regarding the importance of distensibility in aortic disease management \citep{rosnel2024aortic,VANDERLINDEN202366}. 

While CNF distinguishes the two cohorts in the correct direction, the limited separation warrants further investigation along three directions. First, the training data contain very few high-growth cases; enriching the dataset with such cases or applying targeted oversampling may improve tail-region accuracy. Second, rapid aortic growth may be driven by acute or latent processes not yet manifest in biometrics recorded at the preceding visit (roughly two years earlier in this study), placing a fundamental limit on predictability from these covariates alone. Third, the feature set may omit important contributing factors whose inclusion could improve discrimination of high-growth samples.

\section*{Acknowledgments}
\noindent This work was partially supported by the Engineering and Physical Sciences Research Council of the UK (grant number EP/X5257161/1).

\section*{Data availability}
The source code is available from the corresponding author on request. The UK Biobank data used in this study are not publicly available, and access must be obtained directly from UK Biobank.

\bibliographystyle{elsarticle-num-names} 
\bibliography{refs}

\end{document}